\documentclass[aps,prmaterials,twocolumn,superscriptaddress,longbibliography]{revtex4-2}
\usepackage{graphicx}
\usepackage{amsmath}
\usepackage{bm}
\usepackage[colorlinks=true,linkcolor=blue,citecolor=blue,urlcolor=blue]{hyperref}

\newcommand{\SM}{Supplemental Material}
\newcommand{\smref}[1]{\ref{#1}}
\newcommand{\mainref}[1]{\ref{#1}}

\newcommand{\smFFfig}{Fig.~\ref{figS:ff}}
\newcommand{\smLindEq}{Eq.~(\ref{eqS:lindblad})}
\newcommand{\smValTab}{Table~\ref{tabS:validation}}
\newcommand{\smDisc}{main text and Sec.~\ref{smsec:discussion}}
\newcommand{\smFFsec}{Sec.~\ref{smsec:results}}
\newcommand{\smTtwoFig}{Fig.~\mainref{fig:T2}(a) of the main text}

\begin{document}
\title{Spin decoherence sources of room-temperature oxygen--vacancy qubits in 4H-SiC: a classical spin bath validated by a Lindblad cluster-correlation expansion}

\author{Chikara Shinei}
\email{shinei.chikara.fb@u.tsukuba.ac.jp}
\affiliation{Department of Applied Physics, Institute of Pure and Applied Sciences, University of Tsukuba, Tsukuba, Ibaraki 305-8573, Japan}
\affiliation{Japanese-French Laboratory for Semiconductor Physics and Technology J-FAST, CNRS, University Grenoble Alpes, Grenoble INP, University of Tsukuba, Tsukuba, Japan}

\begin{abstract}
PL6, the axial configuration of the newly identified oxygen--vacancy centre $\mathrm{O_CV_{Si}}$ in 4H-SiC, shows a room-temperature Hahn-echo time $T_2=30.7~\mu$s, but what limits its coherence is unknown. We compute it in the nuclear bath and in every electron-spin bath that its formation can leave, with no adjustable parameters. Ligand hyperfine fields freeze the pair flip-flops, and single-spin $T_1$ flips move the bath. In this regime the bath is a classical stochastic field: a classical-bath calculation agrees within 10\% with a cluster-correlation expansion that includes Lindblad $T_1$ jumps. The nuclear bath accounts for $T_2^*$, but reproducing $T_2$ with spins needs $\sim3\times10^{17}$~cm$^{-3}$ of them, more than three orders of magnitude above the irradiation-induced vacancy density. PL5, the basal configuration of the same defect, measured at its zero-field clock transition, is immune to these baths, yet has the same $T_2$. With the measured spin Stark coefficients, PL5 is 30 times more sensitive to electric fields than PL6, so charge noise cannot limit both. Either a neutral strain-type source limits both, or charge traps limit PL5 and an oxygen-related spin bath limits PL6. We give the experiments that distinguish the two.

\end{abstract}
\maketitle


The PL5--PL7 centres in 4H-SiC are bright spin qubits that can be read out optically at room temperature with high contrast~\cite{Li2022,Yan2020}. They were long described as divacancies near a stacking fault~\cite{Li2022,Shafizadeh2025} and listed as unidentified in a recent review~\cite{Zhao2026}. Shiotani \emph{et al.}~\cite{Shiotani2026} have now identified PL5--PL7 and PL1$^*$ as the four configurations of the oxygen--vacancy complex $\mathrm{O_CV_{Si}}$, all of which show the hyperfine sextet of an implanted $^{17}$O nucleus: PL6 is the axial hh configuration and PL5 the basal kh one. They implanted oxygen into an n-type epitaxial layer ($5\times10^{17}$~cm$^{-3}$, net donors $2\times10^{14}$~cm$^{-3}$), annealed at 1750~$^\circ$C, which diffuses the oxygen over more than 2~$\mu$m, and formed the centres by electron irradiation and a second anneal. Single PL6 centres show a dephasing time $T_2^*=2.90~\mu$s (median of eleven centres 1.13~$\mu$s) and a Hahn-echo time $T_2=30.7~\mu$s at 10.3~mT. PL5, a basal centre with transverse splitting $E=15.8$~MHz, shows $T_2=27.7~\mu$s at zero field. Chen \emph{et al.}~\cite{Chen2026} independently reached the same assignment for PL5 and PL6. They also stress that, unlike most spin defects, these centres keep their coherence and charge state within about 2~nm of the surface, which makes them candidates for nanoscale sensing. The echo decays were fitted phenomenologically, and what limits the coherence is not known. The answer decides how the material should be improved: isotope purification helps only if nuclear spins limit the coherence~\cite{Seo2016,Lekavicius2022,Anderson2022}, and other sources require changes to the defect chemistry. The answer is also needed for near-surface centres. There, surface spins and charges add noise of their own, and identifying what limits a shallow centre requires a quantitative account of the noise already present in the bulk. This is needed now, while near-surface sensors based on these centres are being developed.

Spin-bath calculations have reproduced measured coherence times in diamond~\cite{ShineiDMF,ShineiMV,ShineiDim,ShineiLF,Bauch2020}. There, two properties set what limits the coherence. The high lattice symmetry gives most bath spins of one species the same resonance frequency, so resonant pairs flip-flop freely. The spin--lattice relaxation times of NV$^-$ and P1 spins at room temperature are a few milliseconds~\cite{Jarmola2012,Reynhardt1998}, one to three orders of magnitude above $T_2$. Pair flip-flops therefore dominate, except in dilute baths~\cite{ShineiDim}. A room-temperature defect bath in SiC has neither property. Every defect carries ligand $^{29}$Si/$^{13}$C hyperfine fields of up to hundreds of MHz~\cite{Umeda2005,Umeda2007,Son2019} that detune almost every pair, and the bath-spin $T_1$ of 0.1--0.2~ms~\cite{Li2022,Yan2020} is comparable to $T_2$. The bath then moves through incoherent single-spin flips. $\mathrm{O_CV_{Si}}$ thus also serves as a benchmark: it tests how accurately parameter-free spin-bath calculations describe a real material when $T_1$ and $T_2$ are not well separated.

In this Letter we show three things. First, a room-temperature bath driven by $T_1$ flips is quantitatively a classical stochastic field. Second, the nuclear bath accounts for $T_2^*$, but no plausible spin bath accounts for $T_2$. Third, PL5 at its clock transition, together with the measured spin Stark coefficients, restricts the remaining noise to two specific scenarios, which we show how to distinguish.

\emph{Model.}---We consider the paramagnetic defects that electron irradiation and annealing leave in SiC~\cite{Isoya2008,Son2006PRL,Umeda2005,Umeda2007,Umeda2009,Son2019}: $V_\mathrm{Si}^-$, $V_\mathrm{C}^-$, $\mathrm{C_{Si}V_C}$, $\mathrm{C_{2Si}^-}$, the divacancy, $\mathrm{O_CV_{Si}}$ itself and a generic $S=1/2$ centre with weak hyperfine fields, at $10^{15}$--$3\times10^{17}$~cm$^{-3}$ (parameters in \SM, Sec.~\smref{smsec:defects}). Each bath defect carries the static secular detuning of its randomly occupied ligand shells. The bath evolves by kinetic Monte Carlo (KMC). Pair flip-flops occur at golden-rule rates conditioned on the instantaneous detunings and mean fields~\cite{ShineiDMF}, and each spin also steps along its $S^z$ ladder at the rate set by its measured or assumed $T_1$ (0.1--0.2~ms). The qubit coherence follows from these trajectories in two ways. In the classical description, each defect is a classical field $J^{zz}_kx_k(t)$ on the qubit. In the quantum description, the dynamical-mean-field cluster-correlation expansion to second order (DMF-CCE2)~\cite{ShineiDMF}, single defects and pairs evolve quantum mechanically in the field of the outer defects. We extend it so that the clusters relax through their own $T_1$ jumps,
\begin{equation}
\dot X=-2\pi i\left[H_\alpha(t)X-XH_\beta(t)\right]+\sum_{k\in C}\sum_{a\to b}\omega\,\mathcal{D}\!\left[|b\rangle_k\langle a|\right]X ,
\label{eq:lindblad}
\end{equation}
where $X=\langle\alpha|\rho|\beta\rangle$ is the projected cluster operator, $\mathcal{D}[c]X=cXc^\dagger-\{c^\dagger c,X\}/2$, and the jumps are the same $T_1$ ladder as in the KMC. The $^{29}$Si/$^{13}$C bath is treated by CCE2 for natural and isotope-purified material. Details and tests are in \SM, Sec.~\smref{smsec:methods}.

\begin{figure*}[t]
\includegraphics[width=\linewidth]{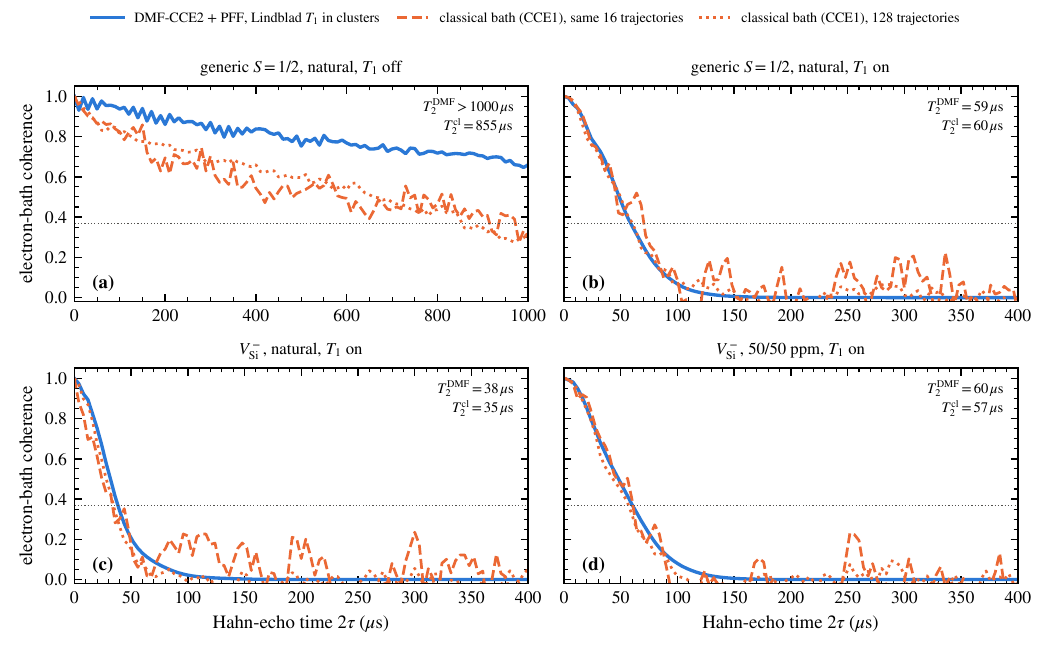}
\caption{\label{fig:validation}Electron-bath Hahn-echo coherence of $\mathrm{O_CV_{Si}}$ at $10^{17}$~cm$^{-3}$ and 30~mT from the quantum DMF-CCE2 (solid) and the classical-bath description (dashed: the same 16 trajectories; dotted: 128 trajectories), averaged over three bath configurations. (a)~Generic $S=1/2$ bath in natural material without $T_1$ flips. (b)--(d)~With $T_1$ flips, as Lindblad jumps in the DMF-CCE2 [Eq.~(\ref{eq:lindblad})] and as KMC events in the trajectories: (b)~generic $S=1/2$, natural; (c)~$V_\mathrm{Si}^-$, natural; (d)~$V_\mathrm{Si}^-$, 50~ppm $^{29}$Si and 50~ppm $^{13}$C. Insets: $1/e$ times.}
\end{figure*}

\emph{A $T_1$-driven bath is classical.}---In natural material the ligand detunings exceed the dipolar couplings at every density considered. At $10^{17}$~cm$^{-3}$ the median pair flip-flop rate is 0.02--0.2~ms$^{-1}$ (about 2~ms$^{-1}$ for $V_\mathrm{Si}^-$), against 2.2--7.5~ms$^{-1}$ for single $T_1$ flips (\SM, Sec.~\smref{smsec:results}). Figure~\ref{fig:validation} compares the two descriptions on identical configurations and trajectories. Without $T_1$ flips [Fig.~\ref{fig:validation}(a)] they disagree: at 1~ms the DMF-CCE2 coherence is still 0.65, whereas the classical one has already decayed to $1/e$ at 0.85~ms. The few undetuned pairs are close pairs whose coherent dynamics the classical trajectories do not capture. With $T_1$ flips [Figs.~\ref{fig:validation}(b)--\ref{fig:validation}(d)], the classical description lies within 10\% of the DMF-CCE2 for detuned and resonant baths and for $S=1/2$ and $S=3/2$ spins ($+3\%$, $-9\%$, $-10\%$, $-6\%$). Incoherent flips interrupt the coherent pair dynamics, and for an isolated spin the Lindblad dynamics of Eq.~(\ref{eq:lindblad}) is exactly telegraph noise (\SM, Sec.~\smref{smsec:tests}). \emph{A defect bath driven by $T_1$ flips is therefore quantitatively a classical stochastic field}, and the quantum cluster dynamics changes $T_2$ by less than the statistical uncertainty. The classical evaluation is 10--100 times cheaper per trajectory, which makes the survey below feasible. The bath $T_1$ also matters directly: a $V_\mathrm{Si}^-$ bath at $10^{17}$~cm$^{-3}$ gives $T_2=59~\mu$s with $T_1=0.1$~ms and more than 1~ms without $T_1$ flips.

\emph{Nuclear bath and $T_2^*$.}---In natural material the nuclear bath gives PL6 a median $T_2^*$ of 1.56~$\mu$s at the measurement field of 10.3~mT, with a 10--90\% range of 1.04--2.55~$\mu$s over configurations. The measured values of single centres, median 1.13~$\mu$s and best 2.90~$\mu$s, fall in this distribution; the lower measured median leaves room for a small non-magnetic contribution. Electron baths shorten $T_2^*$ by less than 25\% up to $10^{17}$~cm$^{-3}$. The nuclear bath therefore sets $T_2^*$, and the spread among centres can arise from the random placement of nearby nuclei. In Ref.~\cite{Shiotani2026}, by contrast, the longer $T_2^*$ after annealing was attributed to reduced low-frequency noise. The nuclear-limited Hahn-echo time is 1.3~ms, 40 times longer than measured, so $T_2$ has another origin.

\begin{figure*}[t]
\includegraphics[width=\linewidth]{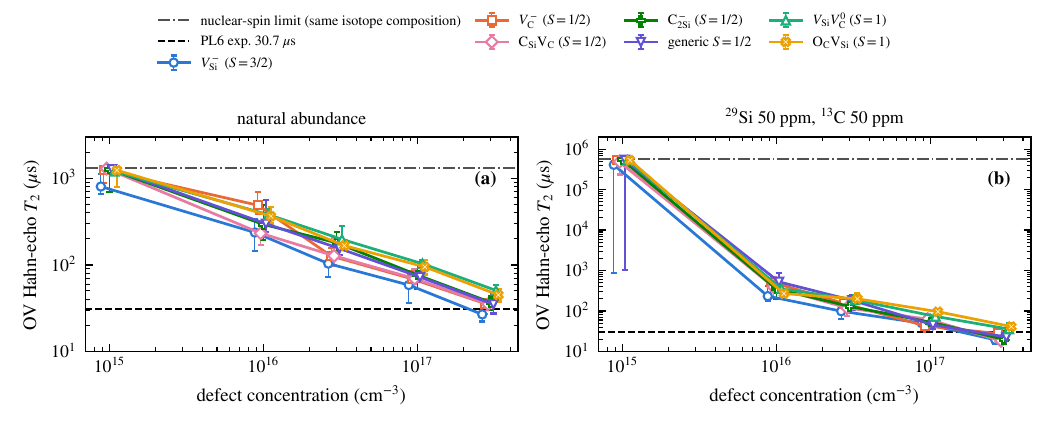}
\caption{\label{fig:T2}Hahn-echo $T_2$ of $\mathrm{O_CV_{Si}}$ at room temperature and 30~mT, electron and nuclear baths combined, for each bath species versus its concentration. (a)~Natural abundance; (b)~50~ppm $^{29}$Si and 50~ppm $^{13}$C (note the different vertical scale). Medians of 16 configurations with 128 trajectories each; error bars give the interquartile range; values near $10^{6}~\mu$s are lower bounds set by the 1-ms window. Dash-dotted line: nuclear limit. Dashed line: measured $T_2$ of single PL6 centres~\cite{Shiotani2026}. The relaxation of the qubit itself, which caps $T_2$ at $2T_1=0.30$--0.37~ms at room temperature, is not included.}
\end{figure*}

\emph{Electron baths and $T_2$.}---Figure~\ref{fig:T2} shows $T_2$ for each bath species. In natural material all species give similar $T_2$ at equal density, within a factor of two above $10^{16}$~cm$^{-3}$: the dynamics is fixed by $T_1$, not by species-specific flip-flops. The electron-bath echo is the same at 30 and 10.3~mT, because the $T_1$ flips that move the bath do not depend on the field. To reach the measured 30.7~$\mu$s, a single species needs $2.5\times10^{17}$~cm$^{-3}$ ($V_\mathrm{Si}^-$), about $4\times10^{17}$~cm$^{-3}$ ($S=1/2$ species) or more (spin-1 species). A bath $T_1$ of 10~$\mu$s would lower this by a factor of 3--7, to about $10^{17}$~cm$^{-3}$. The qubit's own $T_1$ (149--183~$\mu$s~\cite{Li2022,Zhao2026}) bounds $T_2$ only at 0.3~ms. At these densities the computed decays are strongly stretched ($n=0.3$--0.6), whereas the measured decay is nearly exponential ($n=0.87$).

Irradiation cannot supply such a density. The 1750~$^\circ$C anneal precedes the irradiation, so only the irradiation creates vacancies. The EPR spin counts of Umeda \emph{et al.}~\cite{Umeda2007} give an introduction rate of about 0.15~cm$^{-1}$ for paramagnetic vacancy-type defects that survive the annealing. For the single-centre sample ($2\times10^{13}$~cm$^{-2}$) this gives $3\times10^{12}$~cm$^{-3}$. An upper bound that is independent of the irradiation conditions follows from the McKinley--Feshbach cross-section~\cite{McKinley1948} with molecular-dynamics threshold energies~\cite{Li2019TDE}: at most $6\times10^{13}$~cm$^{-3}$ even if every displaced atom stayed paramagnetic (\SM, Sec.~\smref{smsec:displacement}). Both values are more than three orders of magnitude below the required density. If spins limit the PL6 echo, only the oxygen itself is a reservoir of the right size, and only barely: it was implanted at $5\times10^{17}$~cm$^{-3}$ and has since diffused, so its local concentration may be lower.

\begin{figure*}[t]
\includegraphics[width=\textwidth]{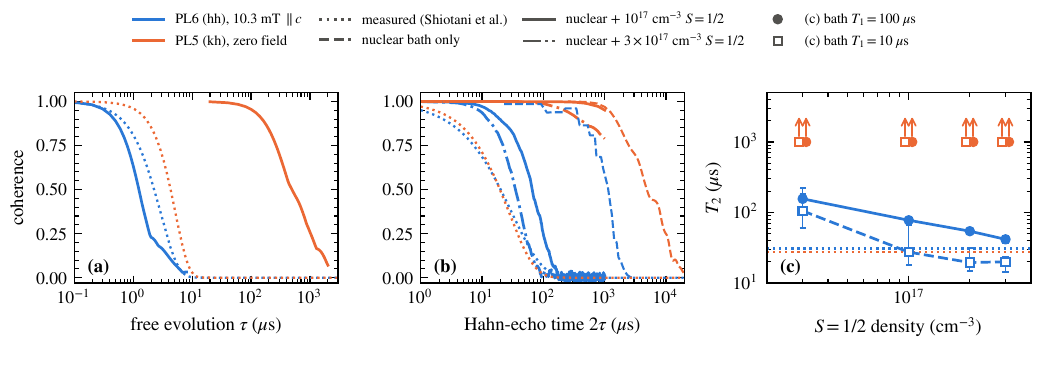}
\caption{\label{fig:pl5}PL5 (kh) at zero field and PL6 (hh) at 10.3~mT along $c$, the conditions of Ref.~\cite{Shiotani2026}, in the same magnetic baths of natural material. (a)~Free-induction decay in the nuclear bath (generalized CCE2, 16 configurations). (b)~Hahn echo: nuclear bath alone (dashed; for PL6 the upper envelope of the $^{13}$C modulation), and combined with a generic $S=1/2$ bath of $10^{17}$ (solid) and $3\times10^{17}$~cm$^{-3}$ (dash-dotted) with $T_1=100~\mu$s. (c)~$1/e$ Hahn-echo time versus $S=1/2$ density for bath $T_1=100~\mu$s (filled) and $10~\mu$s (open); PL6: median and interquartile range over 16 configurations; arrows: no $1/e$ decay within 1~ms. Dotted lines: measured decays and $T_2$~\cite{Shiotani2026}.}
\end{figure*}

\emph{PL5: a test for magnetic noise.}---At zero field the transverse splitting $2E$ of PL5 mixes $|{\pm1}\rangle$, and its $D-E$ transition between $|Z\rangle$ and $|X\rangle$ is a clock transition: $\langle X|\mathbf{S}|X\rangle=\langle Z|\mathbf{S}|Z\rangle=0$, so magnetic fields shift it only in second order~\cite{Onizhuk2021}. We computed both centres at their measured conditions (Fig.~\ref{fig:pl5}; methods in \SM, Sec.~\smref{smsec:pl5}), using the generalized CCE2 for the nuclear bath and a classical vector field with exact diagonalization of the central-spin Hamiltonian for the electron bath. The nuclear bath gives PL5 $T_2^*\approx0.75$~ms and $T_2\approx8$~ms, 150 and 300 times the measured values. The $S=1/2$ densities that bring the PL6 echo down to the measured value leave at least 0.79 of the PL5 echo at 1~ms, for bath $T_1$ of 10 and 100~$\mu$s. Yet the two centres have nearly equal $T_2$. PL5 is therefore limited by non-magnetic noise.

\emph{Electric or strain noise?}---The two centres do not respond equally to electric fields. Falk \emph{et al.}~\cite{Falk2014} measured their ground-state spin Stark coefficients: $d_\parallel=0.96$~Hz\,cm/V for PL6, and $d_\perp=32.5$~Hz\,cm/V ($d_\parallel<3$) for PL5. The PL6 transition moves with $d_\parallel$, because transverse terms enter only in second order. The PL5 $D-E$ transition moves with $d_\perp$ through the $E$ term, so PL5 is about 30 times more sensitive. We modelled fluctuating charges as point-charge traps switching at $10^3$--$10^6$~s$^{-1}$, screened by $\varepsilon_r=10$, and computed the echo exactly (\SM, Sec.~\smref{smsec:charge}). Traps at $4\times10^{15}$--$10^{17}$~cm$^{-3}$ reproduce the PL5 echo and leave PL6 with $T_2\geq0.2$~ms. Reproducing the PL6 echo needs $10^{18}$--$10^{19}$~cm$^{-3}$ of traps, which would cut the PL5 echo to 0.5--5~$\mu$s. Charge noise therefore cannot limit both centres, and two readings remain.
(A$'$)~\emph{A neutral strain-type source limits both.} Strain shifts $D$ of both centres by gigahertz per unit strain~\cite{Falk2014}, so an rms strain of order $10^{-6}$ fluctuating on the 10--100~$\mu$s scale would suffice, and the clock transition offers no protection. The source must carry no net charge, such as neutral two-level systems or mobile defects, because a charged one would act on PL5 thirty times more strongly. The spin density inferred above is then only an upper bound.
(B)~\emph{Different sources.} Charge traps near $10^{16}$~cm$^{-3}$ limit PL5, and a magnetic bath, to which PL5 is immune, limits PL6. This bath would have to be oxygen-related, at about $3\times10^{17}$~cm$^{-3}$, or fewer if faster-relaxing or clustered, and the two $T_2$ would agree within 10\% by coincidence.
In both readings the nuclear bath sets $T_2^*$ of PL6, whereas the $T_2^*$ of PL5, 150 times shorter than its nuclear limit, reflects static non-magnetic inhomogeneity.

\emph{Distinguishing experiments.}---Two experiments separate (A$'$) and (B). The first uses double-quantum echoes of PL6 ($|{-1}\rangle\leftrightarrow|{+1}\rangle$) at 30~mT or more. These double the magnetic sensitivity and cancel shifts of $D$. Our magnetic baths give 0.5--0.7 times the single-quantum $T_2$, as expected in (B), whereas axial strain noise, as in (A$'$), would lengthen it. The second probes PL5 with a static field along its defect axis $z'$, the $\mathrm{O_C}$--$V_\mathrm{Si}$ bond at $109.5^\circ$ from $c$. This field mixes $|X\rangle$ and $|Y\rangle$ and exchanges the protection of the clock transition: the magnetic sensitivity of the $D-E$ transition rises to 0.96 of the free-electron value at 20~G, whereas its sensitivity to $E$, through which charges act, falls as $E/\sqrt{E^2+(\gamma_eB)^2}$ (\SM, Fig.~\smref{figS:pl5field}), as mapped for NV centres around their strain-split anticrossing~\cite{Jamonneau2016}. At 300~G, read at the $^{29}$Si revivals, the nuclear envelope stays above 0.9 to 0.5~ms. Under (B) the charge noise is then suppressed and the magnetic bath of PL6 takes over ($T_2=15$--39~$\mu$s); under (A$'$) $T_2$ stays at 27.7~$\mu$s; with charge traps alone it would exceed 0.1~ms. Because the two readings give similar values, the decisive signature is the response to illumination, the Fermi level or an applied electric field: in (B) it is strong for PL5 at zero field and nearly vanishes at 300~G, in (A$'$) it is absent at both. For PL5 the three zero-field clock transitions shift by $\delta D\mp\delta E$ and $2\delta E$. Charge noise acting on $E$ would shorten the $2E$ echo most, and strain acting on $D$ would leave it longest. EPR of the oxygen-doped layer would identify any oxygen-related spins directly (\SM, Sec.~\smref{smsec:discussion}).

\emph{Outlook.}---For 50~ppm of each isotope the nuclear limits rise to $T_2^*\approx1.4$~ms and $T_2\approx0.56$~s [Fig.~\ref{fig:T2}(b)]. At room temperature, however, the qubit's own $T_1$ caps $T_2$ at 0.29--0.37~ms, against 0.29--0.35~ms in natural material. Isotope purification would therefore mainly lengthen $T_2^*$, to 0.25--0.29~ms, and only if the electron-spin density also falls to near $10^{15}$~cm$^{-3}$ and static non-magnetic inhomogeneity is removed. A longer $T_2$ requires removing the noise source discussed above (\SM, Sec.~\smref{smsec:discussion}). As a benchmark, the calculation reproduces $T_2^*$ and its spread without adjustable parameters where nuclear spins dominate. Because it is accurate there, its failure to reproduce $T_2$ is itself a result: it bounds what spins can do and isolates the part of the decoherence that must have another origin. The classical description validated here applies to any room-temperature qubit whose bath is moved by $T_1$ flips, such as other colour centres in SiC, and cuts the cost of materials screening by one to two orders of magnitude.

\begin{acknowledgments}
This work was supported by JSPS KAKENHI Grant Number JP25K17636.
\end{acknowledgments}

\section*{Data availability}
The data that support the findings of this article are available from the author upon reasonable request.

\bibliography{refs}

\clearpage
\onecolumngrid
\begin{center}
{\large\bfseries Supplemental Material}
\end{center}
\vspace{1em}
\twocolumngrid
\setcounter{section}{0}
\setcounter{figure}{0}
\setcounter{table}{0}
\setcounter{equation}{0}
\renewcommand{\thesection}{S\arabic{section}}
\renewcommand{\thefigure}{S\arabic{figure}}
\renewcommand{\thetable}{S\arabic{table}}
\renewcommand{\theequation}{S\arabic{equation}}


\section{Paramagnetic defects expected in the O$_\mathrm{C}$V$_\mathrm{Si}$ layer}
\label{smsec:defects}

The PL6 centres of Ref.~\cite{Shiotani2026} are formed as follows:
\begin{itemize}
\item $^{16}$O is implanted into a nitrogen-doped n-type epitaxial layer in a 600-nm box profile of $5\times10^{17}$~cm$^{-3}$; the layer of the single-defect sample has a net donor concentration of $2\times10^{14}$~cm$^{-3}$ (other layers $4\times10^{13}$--$4\times10^{14}$~cm$^{-3}$);
\item the layer is annealed at 1750~$^\circ$C under a carbon cap, during which the oxygen diffuses over more than 2~$\mu$m, and for the single-defect sample about 180~nm of the surface is removed by sacrificial oxidation;
\item it is irradiated with 2-MeV electrons, $2\times10^{13}$~cm$^{-2}$ for the single-defect sample and up to $10^{17}$~cm$^{-2}$ for ensembles;
\item it is annealed again at 900~$^\circ$C (single-defect sample) or 800~$^\circ$C (ensembles).
\end{itemize}
Oxygen is not incorporated during epitaxial growth; the oxygen-doped layer is formed by implantation followed by the high-temperature anneal. Because of the diffusion, the local oxygen concentration at a centre is at most the implanted $5\times10^{17}$~cm$^{-3}$ and may be lower.
The 1750~$^\circ$C anneal removes the vacancy-type defects present before irradiation. The electron irradiation then creates silicon and carbon vacancies, and the final anneal converts part of them into vacancy complexes~\cite{Isoya2008}. We therefore consider as bath species the defects that EPR has identified after irradiation and annealing in the 600--1000~$^\circ$C range~\cite{Isoya2008,Son2006PRL,Umeda2005,Umeda2007,Umeda2009,Son2019}: $V_\mathrm{Si}^-$ ($S=3/2$), $V_\mathrm{C}^-$ (HEI1, $S=1/2$), the neutral divacancy $V_\mathrm{Si}V_\mathrm{C}^0$ ($S=1$), $\mathrm{C_{Si}V_C}$ ($S=1/2$) and $\mathrm{C_{2Si}^-}$ ($S=1/2$). We add $\mathrm{O_CV_{Si}}$ itself ($S=1$), which is relevant for ensemble samples. Its four configurations (PL5--PL7 and PL1$^*$) form together; in the single-defect sample of Ref.~\cite{Shiotani2026} PL6 makes up only 6 of 58 identified centres. All four are spin-1 centres with zero-field splittings above 1.1~GHz and are therefore far detuned from each other, so we represent them by the axial hh parameters at their total density. We further add a generic $S=1/2$ centre with only weak ligand hyperfine fields. The generic centre stands for unidentified deep centres, including possible oxygen-related donors, for which no first-principles or EPR hyperfine parameters are available. Table~\ref{tabS:species} lists the parameters. The hyperfine values are the secular couplings for $\mathbf{B}\parallel c$ of the nearest- and next-nearest-neighbour shells. For $\mathrm{C_{2Si}^-}$ the shell values are representative, because the individual couplings are not tabulated.

\begin{table*}[t]
\caption{\label{tabS:species}Bath species: spin $S$, $g$ factor, zero-field splitting $D$ (with Gaussian strain spread $\sigma_D$), secular ligand hyperfine couplings $|A|$ for $\mathbf{B}\parallel c$ (NN: nearest neighbours; NNN: next-nearest neighbours), and the room-temperature spin--lattice relaxation time $T_1$ assumed. Couplings beyond the listed shells are point dipoles out to 15~\AA. Values marked $^\dagger$ are assumptions.}
\begin{ruledtabular}
\begin{tabular}{lcccll}
Species & $S$ & $g$ & $D$ ($\sigma_D$) (MHz) & $|A|$ (MHz) & $T_1$ ($\mu$s)\\
\hline
$V_\mathrm{Si}^-$ (V2)~\cite{Son2019} & 3/2 & 2.0028 & 35 (0.1) & NN $^{13}$C 80, $3\times37$; NNN $12\times8.5$ $^{29}$Si & 100\\
$V_\mathrm{C}^-$ (HEI1)~\cite{Umeda2005} & 1/2 & 2.0040 & -- & NN $^{29}$Si 282, $3\times330$; NNN $^{13}$C $12\times3^\dagger$ & 100$^\dagger$\\
$V_\mathrm{Si}V_\mathrm{C}^0$ (hh)~\cite{Son2006PRL} & 1 & 2.003 & 1336 (0.3) & NN $^{13}$C $3\times58$; $^{29}$Si $3\times12$, $9\times10$ & 200\\
$\mathrm{O_CV_{Si}}$ (PL6)~\cite{Shiotani2026} & 1 & 2.003 & 1350.44 (0.3) & as $V_\mathrm{Si}V_\mathrm{C}^0$ & 200\\
$\mathrm{C_{Si}V_C}$~\cite{Umeda2007} & 1/2 & 2.0035 & -- & $^{13}$C 64; $^{29}$Si $3\times170$ & 100$^\dagger$\\
$\mathrm{C_{2Si}^-}$~\cite{Umeda2009} & 1/2 & 2.0040 & -- & on-site $^{13}$C $2\times100^\dagger$; $^{29}$Si 30, 15$^\dagger$ & 100$^\dagger$\\
generic $S=1/2$ & 1/2 & 2.0030 & -- & weak shells only ($\leq3$) & 100$^\dagger$\\
\end{tabular}
\end{ruledtabular}
\end{table*}

Measured room-temperature $T_1$ values of the spin-1 defects lie at 0.15--0.23~ms~\cite{Li2022,Yan2020,Zhao2026}. For the other species we assume 0.1~ms, and Sec.~\ref{smsec:bathT1res} varies the bath $T_1$ from 10~$\mu$s to 1~ms. We consider four isotope compositions:
\begin{itemize}
\item natural abundance (4.685\% $^{29}$Si, 1.07\% $^{13}$C);
\item 100~ppm $^{29}$Si with 1500~ppm $^{13}$C, as grown in Ref.~\cite{Lekavicius2022};
\item 100~ppm $^{29}$Si with 200~ppm $^{13}$C~\cite{Nagy2019,Anderson2022};
\item 50~ppm of each isotope. No SiC crystal with this composition has been reported. It combines the purities already achieved in single-element crystals of $^{28}$Si~\cite{Tyryshkin2012,Abrosimov2017} and $^{12}$C~\cite{Zhang2026}.
\end{itemize}

\section{Model and methods}
\label{smsec:methods}

\subsection{Qubit and bath Hamiltonian}
The qubit is the $\{|0\rangle,|{-1}\rangle\}$ transition of an $S=1$ $\mathrm{O_CV_{Si}}$ centre at an hh site, with $D=1350.44$~MHz along $c$, in a field $B=30$~mT along $c$. Each bath defect $k$ is a unit with Hamiltonian
\begin{align}
H_k ={}& g_k\mu_B B S_k^z + D_k\left[(S_k^z)^2 - S_k(S_k+1)/3\right] \nonumber\\
& + \delta_k S_k^z + \delta D_k (S_k^z)^2 ,
\end{align}
where $\delta_k=\sum_i A_{k,i} m_{I,i}$ is the static secular hyperfine detuning, the sum running over the ligand nuclei that happen to be spinful. For each defect we sample the occupation of every lattice site within 15~\AA\ with the isotope abundance and draw $m_I=\pm1/2$ at random. Explicit shell values (Table~\ref{tabS:species}) are used where available and point dipoles otherwise. $\delta D_k$ is a Gaussian zero-field-splitting strain. The bath spins interact with each other and with the qubit through the magnetic dipole interaction. The defects are placed at uniformly random positions in a sphere holding about 250 defects, outside a radius of 2~nm from the qubit.

\subsection{Bath dynamics: pair flip-flops and $T_1$ flips}
\label{smsec:kmc}
The bath evolves by kinetic Monte Carlo. A pair flip-flop $(a,b)\to(a',b')$ of two units $k,j$ closer than $3\bar r$ ($\bar r=n^{-1/3}$, with $n$ the defect density) occurs at the golden-rule rate conditioned on the current configuration~\cite{ShineiDMF},
\begin{align}
W &= 2\pi|V|^2\,\frac{e^{-\Delta^2/2\sigma^2}}{\sqrt{2\pi\sigma^2}}, \nonumber\\
\Delta &= \Delta E_k + \Delta E_j + \Delta x_k h_k + \Delta x_j h_j + \Delta x_k G_{kj}\Delta x_j ,
\label{eqS:pff}
\end{align}
where $V$ is the dipolar flip-flop matrix element, $\Delta E$ the change of the unit energies, $h_k$ the instantaneous secular dipolar field of all other units on $k$, $x_k=\langle S_k^z\rangle$, and $\sigma^2=(2|V|)^2+\sigma_0^2$. Because $\Delta$ contains the actual hyperfine and strain detunings, detuned pairs remain frozen.

To this process we add single-unit spin--lattice flips: each unit steps up or down its $S^z$ ladder at a rate $\omega$ per neighbouring-level transition. For a uniform ladder, $\omega=1/(2T_1)$ for $S=1/2$ and $3/2$, and $\omega=1/(3T_1)$ for $S=1$ (the population of $m_s=0$ then relaxes at $3\omega$). These flips enter the same kinetic Monte Carlo as the flip-flops, so the mean fields and the flip-flop detunings follow them. The events are drawn by thinning with an exact upper bound on Eq.~(\ref{eqS:pff}). We tighten this bound using the largest possible mean-field shift, which leaves the process unchanged. The resulting trajectories $x_k(t)$ are the input to both descriptions of the qubit coherence below.

\subsection{Classical-bath description}
In the classical-bath description, the bath is a classical stochastic field. The qubit accumulates the phase
\begin{align}
\phi(t) &= 2\pi\sum_k c_k\int_0^t f(t')\,x_k(t')\,dt', \nonumber\\
c_k &= \left(\langle0|S^z|0\rangle-\langle{-1}|S^z|{-1}\rangle\right)J^{zz}_k ,
\label{eqS:phase}
\end{align}
where $J^{zz}_k$ is the secular dipolar coupling of the qubit to unit $k$ and $f(t)=\pm1$ is the sign function of the pulse sequence. The coherence is $L_e(t)=\mathrm{Re}\,\langle e^{-i\phi(t)}\rangle$, averaged over trajectories and initial states. This is the first-order term of a CCE in which each unit is replaced by its classical trajectory; below we call it ``classical bath (CCE1)''. Taking the real part of the mean removes the bias of $|\langle e^{-i\phi}\rangle|$, which is of order $M^{-1/2}$ for $M$ trajectories. We use $M=128$ trajectories and 16 bath configurations per point.

\subsection{Quantum description: dynamical-mean-field CCE with Lindblad $T_1$}
\label{smsec:lindblad}
To test the classical-bath description, we compute the same coherence with the dynamical-mean-field CCE to second order (DMF-CCE2)~\cite{ShineiDMF}. Single units and pairs of units evolve quantum mechanically. The units outside each cluster act through their trajectories, generated by the same kinetic Monte Carlo (Sec.~\ref{smsec:kmc}).

In the original method the clusters evolve unitarily. The qubit couples to unit $k$ only inside the clusters that contain $k$, so a unitary cluster misses the spin--lattice flips of its own units. We therefore propagate the clusters with a Lindblad master equation. For the projected bath operator $X=\langle\alpha|\rho|\beta\rangle$ of a cluster,
\begin{align}
\dot X ={}& -2\pi i\left[H_\alpha(t)X - XH_\beta(t)\right] \nonumber\\
& + \sum_{k\in C}\sum_{a\to b}\omega\,\mathcal{D}\!\left[|b\rangle_k\langle a|\right]X ,
\label{eqS:lindblad}
\end{align}
where $\mathcal{D}[c]X=cXc^\dagger-\{c^\dagger c,X\}/2$ and the sum runs over the same ladder transitions as in the kinetic Monte Carlo. $H_{\alpha,\beta}(t)$ are the cluster Hamiltonians for the two qubit states in the time-dependent mean field of the outer units, and the branches are exchanged at every $\pi$ pulse. We integrate Eq.~(\ref{eqS:lindblad}) step by step with a symmetric (Strang) splitting. The $T_1$ jumps commute with the $S^z$ terms, so the splitting error comes only from the small non-secular terms. For a pair, the dissipator factorizes into two single-unit factors.

We tested the implementation in three ways:
\begin{itemize}
\item without dissipation it reproduces the unitary propagation to $10^{-12}$;
\item with empty jump lists it reproduces the original DMF-CCE2 to $10^{-10}$;
\item for an isolated $S=1/2$ unit it reproduces an independent two-state Markov (telegraph) calculation to $10^{-3}$ (Sec.~\ref{smsec:tests}).
\end{itemize}
In the comparisons below, both descriptions use the same bath configurations and the same kinetic-Monte-Carlo trajectories, and the same $T_1$ ladder enters both.

\subsection{Nuclear bath}
The nuclear-spin bath is computed with the conventional CCE to second order, for 24 random $^{29}$Si/$^{13}$C configurations per isotope composition. Nuclei within 4~\AA\ of the qubit are excluded: their couplings produce resolved hyperfine lines that are fitted separately in experiments~\cite{Shiotani2026}. At 30~mT the $^{29}$Si electron-spin echo envelope modulation (ESEEM) is deep ($f_L=254$~kHz). We therefore evaluate the Hahn-echo envelope at the modulation revivals $2\tau=k/f_L$. As a check of this part, the same calculation gives a $^{13}$C-limited $T_2^*$ of 1.59~$\mu$s for NV$^-$ in natural diamond (median of single configurations), close to the 1.48~$\mu$s measured in Ref.~\cite{Blinder2024}.

\subsection{Total coherence}
The electron-bath and nuclear-bath coherences are multiplied on a common time grid, $L=L_eL_n$. $T_2$ and $T_2^*$ are defined as the $1/e$ times of $L$, and the stretch exponent $n$ is fitted to $L=\exp[-(t/T)^n]$. We report the median over 16 bath configurations, with the interquartile range (25th--75th percentile) of configurations as error bars. Further numerical details are in the Sec.~\ref{smsec:numerics}.

\section{Additional results}
\label{smsec:results}
\subsection{Nuclear bath: the dephasing time}\label{smsec:nuc}
\begin{figure*}[t]
\includegraphics[width=\linewidth]{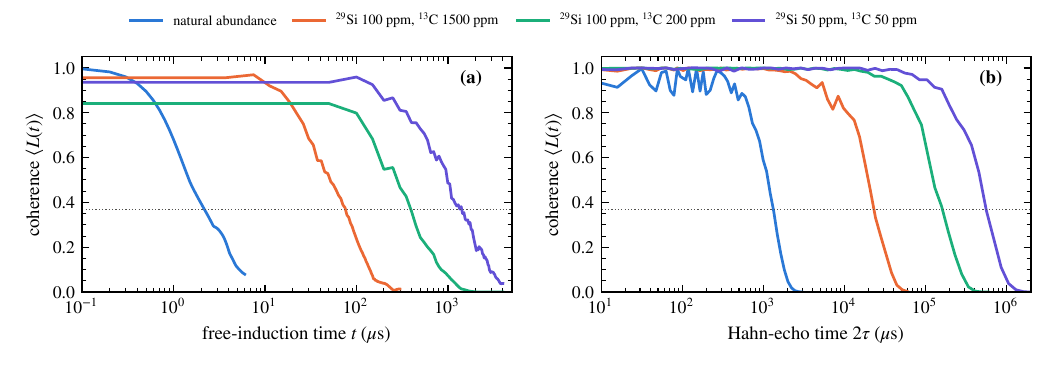}
\caption{\label{figS:nuclear}Coherence of $\mathrm{O_CV_{Si}}$ (hh) in the $^{29}$Si/$^{13}$C nuclear-spin bath at 30~mT, averaged over 24 configurations, for four isotope compositions. (a)~Free-induction decay. In the purified cases, the initial drop below 1 comes from configurations with a nuclear spin within a few shells of the qubit. (b)~Hahn-echo envelope, evaluated at the $^{29}$Si modulation revivals. Dotted lines: $1/e$.}
\end{figure*}

Figure~\ref{figS:nuclear} shows the coherence in the nuclear bath. In natural material the ensemble-averaged free-induction decay reaches $1/e$ at $T_2^*=2.2~\mu$s. The median over single configurations is 2.4~$\mu$s, with interquartile range 1.8--3.4~$\mu$s. The measurements were made at 10.3~mT, where the nuclear bath gives a shorter median of 1.56~$\mu$s; the measured values, a median of 1.13~$\mu$s over eleven centres and a best value of 2.90~$\mu$s, fall within the computed distribution at that field (main text). The electron-spin baths shorten $T_2^*$ by less than 25\% up to $10^{17}$~cm$^{-3}$, and by at most a factor of two at $3\times10^{17}$~cm$^{-3}$ (Fig.~\ref{figS:T2star}). The dephasing time of PL6 is therefore set by the nuclear bath.

Isotope purification lengthens $T_2^*$ to 76~$\mu$s, 0.39~ms and 1.4~ms for the three purified compositions. It lengthens the nuclear-limited Hahn-echo time from 1.33~ms in natural material to 23~ms, 0.16~s and 0.56~s. The measured $T_2=30.7~\mu$s is 40 times shorter than the nuclear limit, so another source must limit it.

\subsection{Flip-flops are frozen; $T_1$ moves the bath}
\begin{figure*}[t]
\includegraphics[width=\linewidth]{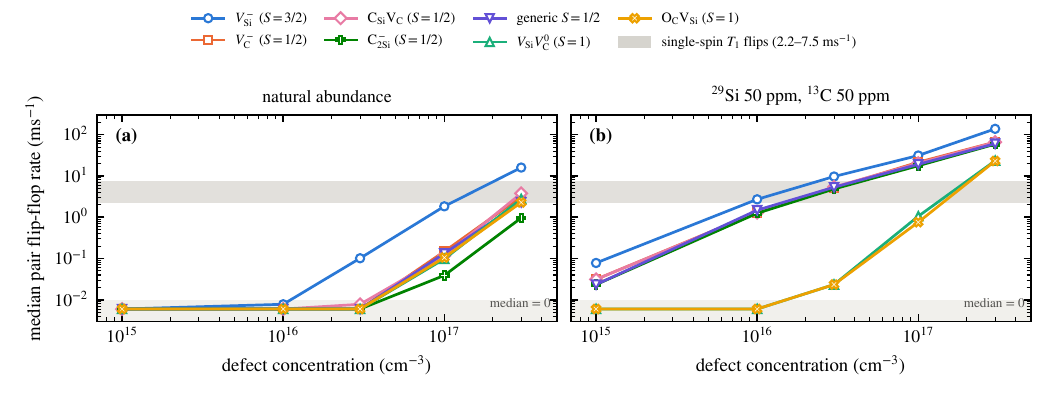}
\caption{\label{figS:ff}Median pair flip-flop rate per bath spin, from the kinetic Monte Carlo with $T_1$ flips. (a)~Natural abundance; (b)~50~ppm $^{29}$Si and 50~ppm $^{13}$C. Points in the light strip at the bottom have a median of zero: more than half of the spins make no flip-flop in the 1-ms window. Grey band: rates of single-spin $T_1$ flips (2.2--7.5~ms$^{-1}$).}
\end{figure*}

Figure~\ref{figS:ff} compares the pair flip-flop rate with the rate of single $T_1$ flips. In natural material the ligand hyperfine detunings, of order MHz to hundreds of MHz, exceed the dipolar couplings at every concentration considered. Up to $3\times10^{16}$~cm$^{-3}$ the median flip-flop rate is at most about $0.1$~ms$^{-1}$, and at $10^{17}$~cm$^{-3}$ it is 0.02--0.2~ms$^{-1}$. In this regime the single $T_1$ flips, at 2.2--7.5~ms$^{-1}$, dominate the bath dynamics. Only $V_\mathrm{Si}^-$, whose many weak $^{29}$Si couplings leave a narrower detuning distribution, reaches 2~ms$^{-1}$ at $10^{17}$~cm$^{-3}$. Flip-flops become comparable to the $T_1$ flips only at $3\times10^{17}$~cm$^{-3}$.

In the 50/50~ppm material the detunings almost vanish, and the $S=1/2$ and $V_\mathrm{Si}^-$ baths flip-flop 1--2 orders of magnitude faster: 18--31~ms$^{-1}$ at $10^{17}$~cm$^{-3}$. The spin-1 baths remain slow (about 1~ms$^{-1}$), because the zero-field-splitting strain of 0.3~MHz detunes them.

The bath $T_1$ therefore matters. Consider a $V_\mathrm{Si}^-$ bath of $10^{17}$~cm$^{-3}$ in natural material. With $T_1=0.1$~ms it gives $T_2=59~\mu$s. Without $T_1$ flips, the quantum DMF-CCE2 gives more than 1~ms (Sec.~\ref{smsec:classical}); even the classical description, which overestimates the decoherence of such frozen baths, gives 0.2--0.5~ms (Fig.~\ref{figS:prelim} and Sec.~\ref{smsec:noT1}).

\subsection{A $T_1$-driven bath is classical}
\label{smsec:classical}
\begin{table*}[t]
\caption{\label{tabS:validation}Electron-bath $T_2$ ($\mu$s) at $10^{17}$~cm$^{-3}$ from the quantum DMF-CCE2 and from the classical-bath description on the same configurations. The values are $1/e$ times of the configuration-averaged curves; $N_\mathrm{dyn}$ is the mean number of pairs treated dynamically.}
\begin{ruledtabular}
\begin{tabular}{lcccc}
Bath, isotopes, $T_1$ & $N_\mathrm{dyn}$ & DMF-CCE2 & classical (same 16) & classical (128)\\
\hline
$S=1/2$, natural, off & 14 & $>1000$ & 855 & 855\\
$S=1/2$, natural, on & 16 & 58.8 & 70.2 & 60.4\\
$S=1/2$, 50/50~ppm, on & 483 & 59.7 & 55.8 & 54.4\\
$V_\mathrm{Si}^-$, natural, on & 41 & 38.4 & 33.4 & 34.6\\
$V_\mathrm{Si}^-$, 50/50~ppm, on & 430 & 60.4 & 60.6 & 56.9\\
\end{tabular}
\end{ruledtabular}
\end{table*}

Figure~\mainref{fig:validation} and Table~\ref{tabS:validation} compare the quantum DMF-CCE2 with the classical-bath description on identical bath configurations and identical trajectories.

Without $T_1$ flips [Fig.~\mainref{fig:validation}(a)], the two descriptions disagree. The classical description decays more than twice as fast: at 1~ms the DMF-CCE2 coherence is still 0.65, while the classical one reached $1/e$ at 0.85~ms. In natural material the few pairs that are not detuned are close pairs. We attribute the difference to their coherent dynamics, which in the quantum clusters is detuned by the field of the qubit itself; the classical trajectories do not contain this effect. Without $T_1$, the two descriptions agree within 25\% only for the resonant 50/50~ppm $S=1/2$ and $V_\mathrm{Si}^-$ baths. For the strain-detuned spin-1 bath they again differ by more than a factor of two (Sec.~\ref{smsec:noT1}).

With $T_1$ flips [Figs.~\mainref{fig:validation}(b)--\mainref{fig:validation}(d)], the two descriptions agree. The classical description with 128 trajectories lies within 10\% of the DMF-CCE2 in all four cases: $+3\%$, $-9\%$, $-10\%$ and $-6\%$. On the same 16 trajectories the deviation is at most 19\%, which is comparable to the spread between bath configurations. This holds for detuned (natural) and for resonant (50/50~ppm) baths, and for $S=1/2$ as well as $S=3/2$ spins.

The reason is that incoherent spin--lattice flips interrupt the coherent pair dynamics within $T_1$. The noise the qubit sees then comes from incoherent jumps of each bath spin, which a classical stochastic field represents exactly; for an isolated unit the Lindblad dynamics of Eq.~(\ref{eqS:lindblad}) is equivalent to telegraph noise (Sec.~\ref{smsec:tests}).

\emph{We conclude that a defect spin bath at room temperature, driven by incoherent $T_1$ flips, is quantitatively described as a classical stochastic field generated by kinetic Monte Carlo.} The quantum cluster dynamics changes $T_2$ by less than the statistical uncertainty. Where the classical description fails is the regime of slow, purely coherent baths [Fig.~\mainref{fig:validation}(a)], which occurs at cryogenic temperatures.

The classical description is also much cheaper. Both descriptions use the same kinetic-Monte-Carlo trajectories; the difference lies in the coherence evaluation. For the $V_\mathrm{Si}^-$ 50/50~ppm bath, the Lindblad DMF-CCE2 propagates 430 dynamical pairs in 256-dimensional Liouville space and takes about 150~s per trajectory on one core. The classical description, including the trajectory generation, takes about 3~s per trajectory. For the detuned natural baths, with few dynamical pairs, the gain is about a factor of ten. This makes the survey of seven species, five concentrations and four isotope compositions feasible.

A single configuration can still deviate. When a defect sits within a few nanometres of the qubit, the classical description misses the suppression of that defect's dynamics by the qubit field (frozen core), and $T_2$ is shorter; in one $V_\mathrm{Si}^-$ configuration the classical value is 8.9~$\mu$s against 30.6~$\mu$s. Such configurations shift the ensemble median only slightly.

\subsection{Hahn-echo time versus defect species and concentration}
Figure~\mainref{fig:T2} shows the Hahn-echo time of $\mathrm{O_CV_{Si}}$ in each bath, combined with the nuclear bath. In natural material all species give similar $T_2$ at equal density, within a factor of two above $10^{16}$~cm$^{-3}$. The density, not the chemical identity of the defect, sets $T_2$. The reason is that the bath dynamics is fixed by $T_1$ rather than by species-specific flip-flops.

$V_\mathrm{Si}^-$ is the most effective species: $T_2=59~\mu$s at $10^{17}$~cm$^{-3}$, through its larger moment ($S=3/2$) and faster $T_1$ ladder. To reach the measured 30.7~$\mu$s, a single species needs a density of
\begin{itemize}
\item $2.5\times10^{17}$~cm$^{-3}$ for $V_\mathrm{Si}^-$ (27~$\mu$s at $3\times10^{17}$);
\item just above $3\times10^{17}$~cm$^{-3}$ for the $S=1/2$ species, $V_\mathrm{C}^-$, $\mathrm{C_{Si}V_C}$, $\mathrm{C_{2Si}^-}$ and the generic centre (35--37~$\mu$s at $3\times10^{17}$; about $4\times10^{17}$~cm$^{-3}$ by extrapolation);
\item well above $3\times10^{17}$~cm$^{-3}$ for the spin-1 species (45--51~$\mu$s at $3\times10^{17}$).
\end{itemize}

In the 50/50~ppm material the required densities are similar: $(1.8$--$2.3)\times10^{17}$~cm$^{-3}$ for $V_\mathrm{Si}^-$ and the $S=1/2$ species, and above $3\times10^{17}$~cm$^{-3}$ for the spin-1 species. Resonant flip-flops add little once $T_1$ flips already move the bath.

The shape of the decay also constrains the bath. At the densities that reproduce the measured $T_2$, the calculated echo decays are strongly stretched, with $n=0.33$--0.55 at $3\times10^{17}$~cm$^{-3}$ and 0.57--0.77 at $10^{17}$~cm$^{-3}$. The measured decay is nearly exponential ($n=0.87$). A uniform random bath gives $n\approx0.8$--1.1 only near $3\times10^{16}$~cm$^{-3}$, where $T_2$ is 100--200~$\mu$s.

\subsection{Bath $T_1$ and the qubit's own $T_1$}
\label{smsec:bathT1res}
A shorter bath $T_1$ shortens $T_2$ between 1~ms and 30~$\mu$s for every species and density studied (Fig.~\ref{figS:bathT1}). It continues to do so down to 10~$\mu$s, except for the weakest bath, the generic $S=1/2$ centre at $3\times10^{16}$~cm$^{-3}$, where motional narrowing sets in. With $T_1=10~\mu$s, $V_\mathrm{Si}^-$ and the divacancy at $10^{17}$~cm$^{-3}$ give $T_2=27$--28~$\mu$s and the generic $S=1/2$ centre 36~$\mu$s, close to the measured value. A bath of fast-relaxing spins would thus reduce the required density by a factor of 3--7, to about $10^{17}$~cm$^{-3}$.

The qubit's own spin--lattice relaxation does not limit $T_2$. With the measured room-temperature $T_1$ of PL6, 149~$\mu$s~\cite{Li2022} or 183~$\mu$s~\cite{Zhao2026}, combined with the nuclear bath, $T_2$ is bounded by 0.29--0.35~ms. This is ten times longer than measured.

\section{Extended discussion}
\label{smsec:discussion}
\paragraph*{Which spins limit $T_2$?}
Reproducing the PL6 echo with electron spins requires about $3\times10^{17}$~cm$^{-3}$ of them with room-temperature $T_1\approx0.1$~ms. The vacancy-type defects cannot supply this. The 1750~$^\circ$C anneal precedes the irradiation, so only the irradiation creates vacancies. We estimate their density from the EPR spin counts of Umeda \emph{et al.}~\cite{Umeda2007}. After $4\times10^{18}$~cm$^{-2}$ of 3-MeV electrons at 800--850~$^\circ$C, they found $3.2\times10^{17}$~cm$^{-3}$ of $\mathrm{C_{Si}V_C^+}$ and $2.5\times10^{17}$~cm$^{-3}$ of $V_\mathrm{C}^+$, plus about $10^{16}$~cm$^{-3}$ of $V_\mathrm{Si}V_\mathrm{C}^0$. These defects survive annealing up to 1000~$^\circ$C. This gives an introduction rate of about 0.15~cm$^{-1}$ for paramagnetic vacancy-type defects that are stable at the annealing temperatures used for $\mathrm{O_CV_{Si}}$. Applied to the doses of Ref.~\cite{Shiotani2026}, this rate gives about $3\times10^{12}$~cm$^{-3}$ for the single-defect sample ($2\times10^{13}$~cm$^{-2}$, 900~$^\circ$C), almost five orders of magnitude below the required density. The highest dose used for ensembles ($10^{17}$~cm$^{-2}$, 800~$^\circ$C) gives about $1.5\times10^{16}$~cm$^{-3}$, still more than an order of magnitude short. The irradiation temperature and the Fermi level, which sets the paramagnetic charge state, differ between the two experiments, so this rate is uncertain by a factor of a few. A bound that does not depend on these conditions follows from the displacement cross-section. With the McKinley--Feshbach cross-section~\cite{McKinley1948} and molecular-dynamics threshold energies~\cite{Li2019TDE}, the recombination-free rate at 2~MeV is 1.3--2.9~cm$^{-1}$, and 3~MeV raises it by at most 25\% (Sec.~\ref{smsec:displacement}). Even if every displaced atom left a paramagnetic vacancy, the single-defect sample, on which $T_2$ was measured, would contain at most $6\times10^{13}$~cm$^{-3}$, more than three orders of magnitude below the required density. The $\mathrm{O_CV_{Si}}$ centres themselves, and the divacancies formed with them, are at most a fraction of the vacancy density.

If spins limit the echo of PL6, the only reservoir of the right size is the oxygen itself, implanted at $5\times10^{17}$~cm$^{-3}$. This is an upper bound: the oxygen diffuses over more than 2~$\mu$m during the 1750~$^\circ$C anneal, so its concentration at the centres may be lower. If a large part of the oxygen forms paramagnetic centres, for example donor-like oxygen complexes, it could account for the measured $T_2$ of PL6 [reading (B) of the main text]. A faster spin--lattice relaxation of these centres ($T_1\sim10~\mu$s) would lower the required paramagnetic fraction to about 20\%.

\paragraph*{Strain noise.}
Static strain only broadens the line and is refocused. To limit $T_2$, the strain must fluctuate on the 10--100~$\mu$s scale. Thermal phonons are far too fast and enter only through $T_1$. A slow source is needed. The capture and emission of carriers at nearby traps produces both a Coulomb field and a local lattice relaxation, but the measured Stark coefficients show that its Coulomb field would dominate at PL5. The source in reading (A$'$) must therefore be neutral.

\paragraph*{Hints from relaxation spectroscopy.}
Guo \emph{et al.}~\cite{Guo2025} observed dips in the $T_1$ of PL6, which they treated as a divacancy-type centre, at 482~G and 241~G. The first corresponds to the ground-state level anticrossing ($B=D/\gamma_e$). The second is where the $|0\rangle\leftrightarrow|{-1}\rangle$ transition of PL6 is resonant with an $S=1/2$, $g\approx2$ spin, i.e.\ cross-relaxation with an $S=1/2$ bath. This is direct, if qualitative, evidence for $S=1/2$ centres near PL6 centres. The fields used for coherence measurements (0, about 80, 103~G) and the 300~G of this work are far from both resonances.

\paragraph*{The shape of the decay.}
The nearly exponential decay measured argues against a uniform dense bath, which in our calculations gives $n\approx0.3$--0.6. Several mechanisms outside our model give more exponential decays:
\begin{itemize}
\item a spatially inhomogeneous distribution of paramagnetic centres, for example their accumulation near the $\mathrm{O_CV_{Si}}$ centres [reading (B) of the main text];
\item a few neutral fluctuators near each centre, such as two-level systems [reading (A$'$) of the main text]; for PL5, charge fluctuations of nearby traps act in the same way;
\item a bath relaxing much faster than $T_2$, whose noise is close to white.
\end{itemize}

\paragraph*{Experiments.}
The following measurements would discriminate these possibilities:
\begin{itemize}
\item EPR of the oxygen-doped layer, preferably on ensemble samples, compared with layers of different oxygen content;
\item the field dependence of $T_1$ around 241~G, whose depth measures the density of $S=1/2$ partners;
\item double electron--electron resonance on single PL6 centres, which identifies the $g$ factor and density of the bath spins directly;
\item the echo of PL5 with a static field along its defect axis $z'$, the $\mathrm{O_C}$--$V_\mathrm{Si}$ bond at $109.5^\circ$ from $c$, which exchanges the protection of the clock transition (Fig.~\ref{figS:pl5field}). The magnetic sensitivity of the $D-E$ transition rises to 0.96 of the free-electron value at 20~G, whereas its sensitivity to a change of $E$, the channel through which charges act on PL5, falls as $E/\sqrt{E^2+(\gamma_eB)^2}$. The same competition between magnetic and electric noise has been mapped for single NV centres around their strain-split zero-field anticrossing~\cite{Jamonneau2016}. The field should be about 300~G or more, with the echo read at the $^{29}$Si revivals, because at lower fields the nuclear bath alone modulates and shortens the echo. In reading (B) the charge noise is then suppressed by a factor of 10--30 and the magnetic bath that limits PL6 takes over, giving 15--39~$\mu$s; in (A$'$) $T_2$ stays at 27.7~$\mu$s. With charge traps alone, without a dense spin bath, the echo would lengthen beyond 0.1~ms. A large increase of $T_2$ would therefore show that the zero-field noise of PL5 acts through $E$ and that no dense spin bath is present. Because (A$'$) and (B) give similar values, they are separated by combining this field with the electric perturbations below;
\item double-quantum echoes (Table~\ref{tabS:dq}). For PL6 the $|{-1}\rangle\leftrightarrow|{+1}\rangle$ coherence doubles the magnetic sensitivity and cancels shifts of $D$. Our baths give a double-quantum $T_2$ of 0.5--0.7 times the single-quantum value for magnetic noise, as expected in (B). Axial strain noise, as in (A$'$), would instead give a much longer double-quantum $T_2$, and transverse electric or strain terms, which couple $|{\pm1}\rangle$, enter only in second order, suppressed by their splitting $2\gamma_eB$. At 10.3~mT the nuclear modulation of the double-quantum echo is deep, so a field of 30~mT or more is preferable. For PL5 at zero field, all three transitions, $|Z\rangle\leftrightarrow|X\rangle$ ($D-E$), $|Z\rangle\leftrightarrow|Y\rangle$ ($D+E$) and $|X\rangle\leftrightarrow|Y\rangle$ ($2E=31.6$~MHz), are clock transitions. In our magnetic baths they keep $T_2$ in the millisecond range. Their frequencies shift by $\delta D-\delta E$, $\delta D+\delta E$ and $2\delta E$, so comparing their echoes separates axial from transverse noise. Charge noise acts mainly through $E$ and would shorten the $2E$ transition most, as in (B); strain acting on $D$, as in (A$'$), would leave it longest;
\item the dependence of $T_2$ on illumination (wavelength and power) and on the Fermi level, which change the charge state of nearby traps, and on an applied electric field. In reading (B) these would change the PL5 echo much more than the PL6 echo at zero field, and hardly at all at 300~G along $z'$; in (A$'$) neither would change much.
\end{itemize}

\paragraph*{Isotope engineering.}
The nuclear-spin limits rise to $T_2^*\approx1.4$~ms and $T_2\approx0.56$~s for 50~ppm of each isotope (Fig.~\ref{figS:nuclear}). These limits can be reached only if the electron-spin density is reduced at the same time. At $10^{16}$~cm$^{-3}$ the electron bath already caps $T_2$ at 0.2--0.5~ms and $T_2^*$ at 0.04--0.8~ms [Fig.~\mainref{fig:T2}(b) and Fig.~\ref{figS:T2star}]. Near $10^{15}$~cm$^{-3}$ the nuclear limit is recovered. These values do not include the relaxation of the qubit itself, which multiplies the coherence by $e^{-t/2T_1}$ (Sec.~\ref{smsec:qubitT1}). At room temperature, with $T_1=149$--183~$\mu$s, it lowers the ceilings for 50~ppm of each isotope to $T_2=0.29$--0.37~ms and $T_2^*=0.25$--0.29~ms, against 0.29--0.35~ms and 2.2~$\mu$s (configuration-averaged decay) in natural material. Isotope purification therefore hardly raises the $T_2$ that can be reached at room temperature; it mainly lengthens $T_2^*$. A longer $T_2$ requires removing the noise source discussed above. With $10^{16}$~cm$^{-3}$ of electron spins the medians for the different bath species, relaxation included, are $T_2=0.16$--0.26~ms in natural and 0.17--0.26~ms in purified material, and $T_2^*=0.04$--0.17~ms in purified material. The longer nuclear limits are relevant only where the qubit $T_1$ is longer, for example at low temperature.


\section{Dephasing time versus electron-bath density}\label{smsec:T2star}
\label{sm:T2star}

\begin{figure*}[t]
\includegraphics[width=\linewidth]{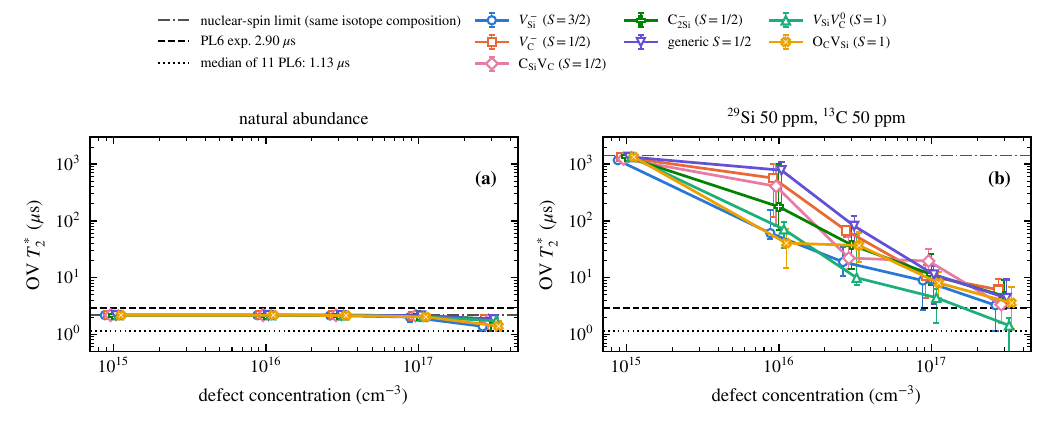}
\caption{\label{figS:T2star}Free-induction dephasing time $T_2^*$ of $\mathrm{O_CV_{Si}}$, electron and nuclear baths combined, versus the density of each bath species. (a)~Natural abundance; (b)~50~ppm $^{29}$Si and 50~ppm $^{13}$C. Medians of 16 configurations with 128 trajectories each; error bars give the interquartile range (25th--75th percentile) of configurations. Values near $10^{6}~\mu$s are limited by the 1-ms simulation window and are lower bounds. Dash-dotted line: nuclear-spin limit of the same isotope composition. The relaxation of the qubit itself is not included. Dashed and dotted lines: measured $T_2^*$ of the PL6 centre of Fig.~1(h) of Ref.~\cite{Shiotani2026} and the median of eleven PL6 centres, both at 10.3~mT.}
\end{figure*}

In natural material, $T_2^*$ stays within 25\% of the nuclear limit (2.2~$\mu$s) up to $10^{17}$~cm$^{-3}$ for every species, and decreases to 1.4--1.9~$\mu$s at $3\times10^{17}$~cm$^{-3}$ (Fig.~\ref{figS:T2star}). In the 50/50~ppm material the electron bath dominates above $10^{15}$~cm$^{-3}$. At $10^{16}$~cm$^{-3}$, $T_2^*$ ranges from 41~$\mu$s ($\mathrm{O_CV_{Si}}$) to 0.78~ms (generic $S=1/2$).
\section{Numerical details}\label{smsec:numerics}
\label{sm:numerics}

\begin{table*}[t]
\caption{\label{tabS:numerics}Numerical parameters.}
\begin{ruledtabular}
\begin{tabular}{ll}
Quantity & Value\\
\hline
Magnetic field & 30~mT $\parallel c$\\
Qubit & $\mathrm{O_CV_{Si}}$, hh site, $|0\rangle\leftrightarrow|{-1}\rangle$, $D=1350.44$~MHz, $g=2.003$\\
Bath defects per configuration & $\approx250$ (Poisson), uniform in a sphere, $r>2$~nm\\
Configurations per point & 16 (natural, 50/50~ppm, with $T_1$); 3 (without $T_1$ and other compositions, preliminary)\\
Trajectories per configuration & 128 (real-part estimator); 32 ($|\cdot|$ estimator, preliminary)\\
Flip-flop cutoff & $3\bar r$, $\bar r=n^{-1/3}$\\
Hyperfine sampling radius & 15~\AA\ (explicit shells, point dipoles beyond)\\
Time step & 0.5~$\mu$s\\
Windows & Hahn echo up to 1~ms; free-induction decay up to 0.2~ms\\
Nuclear CCE & order 2, 24 configurations, nuclei within 4~\AA\ excluded\\
Nuclear Hahn echo & envelope at the $^{29}$Si revivals $2\tau=k/f_L$, $f_L=253.96$~kHz\\
DMF-CCE2 comparison & 150 defects, 16 trajectories, 3 configurations, step 2~$\mu$s\\
 & pair radius $1.5\bar r$, screening tolerance 0.02\\
\end{tabular}
\end{ruledtabular}
\end{table*}

Table~\ref{tabS:numerics} lists the numerical parameters. Each point is computed for 16 independent bath configurations. Each configuration has its own positions, isotope occupations, nuclear spin projections and zero-field-splitting strains. For each configuration we generate 128 kinetic-Monte-Carlo trajectories with random initial states. The electron-bath coherence of a configuration is the real part of the trajectory average.

The coherence is combined with the nuclear-bath curve of the same isotope composition on a common time grid. When the electron curve has not decayed below 0.5 inside the window, it is held at its last value beyond the window instead of extrapolated. This choice is conservative: it does not overstate the electron-bath decoherence. The flip-flop rates in \smFFfig\ are counted for the defects in the inner half of the sphere, to avoid the depleted surroundings of the outer defects.

\section{Bath $T_1$ dependence and preliminary results}\label{smsec:bathT1}
\label{sm:prelim}

\begin{figure}[t]
\includegraphics[width=0.62\linewidth]{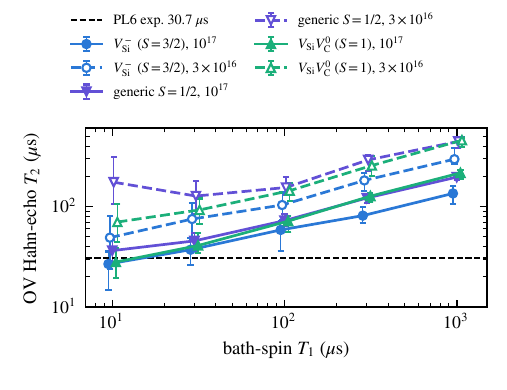}
\caption{\label{figS:bathT1}Hahn-echo $T_2$ of $\mathrm{O_CV_{Si}}$ (electron and nuclear baths, natural abundance) versus the room-temperature $T_1$ assumed for the bath spins. Filled symbols and solid lines: $10^{17}$~cm$^{-3}$; open symbols and dashed lines: $3\times10^{16}$~cm$^{-3}$. Medians of 16 configurations with 128 trajectories each; error bars give the interquartile range of configurations.}
\end{figure}

Figure~\ref{figS:bathT1} shows $T_2$ for bath $T_1$ between 10~$\mu$s and 1~ms. $T_2$ decreases as the bath relaxes faster, by a factor of 5--8 from 1~ms to 10~$\mu$s at $10^{17}$~cm$^{-3}$. For a classical telegraph field of amplitude $b$ and switching rate $\gamma$, motional narrowing requires $\gamma\gg2\pi b$. At $10^{17}$~cm$^{-3}$ the static electron-bath dephasing time is 4--20~$\mu$s [Fig.~\ref{figS:T2star}(b)], so narrowing would need a bath $T_1$ well below 10~$\mu$s. At $3\times10^{16}$~cm$^{-3}$ the static field is weaker, and the generic $S=1/2$ bath, the weakest one studied, reaches the onset of narrowing: its $T_2$ has a minimum of 127~$\mu$s at $T_1=30~\mu$s and rises to 175~$\mu$s at 10~$\mu$s, with a wide spread among configurations. $V_\mathrm{Si}^-$ ($S=3/2$) and the divacancy ($S=1$) at the same density still decrease down to 10~$\mu$s.

\begin{figure*}[t]
\includegraphics[width=\linewidth]{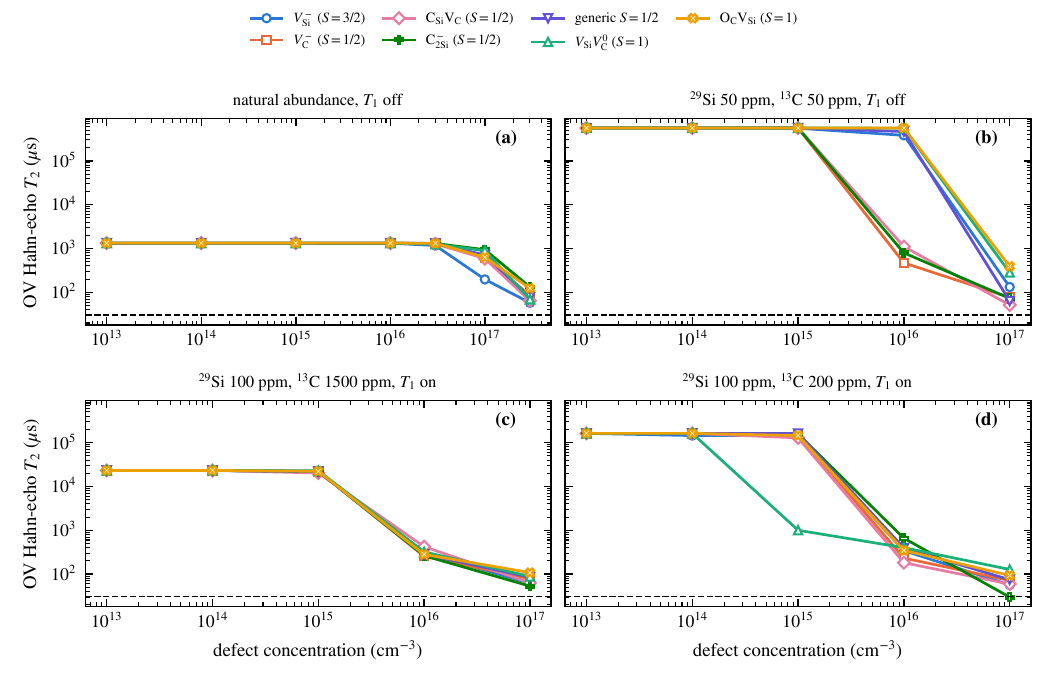}
\caption{\label{figS:prelim}Preliminary results: three configurations with 32 trajectories, $|\cdot|$ estimator. (a), (b)~Without bath $T_1$ flips, natural and 50/50~ppm material. (c), (d)~With $T_1$ flips, for 100~ppm $^{29}$Si with 1500~ppm $^{13}$C and with 200~ppm $^{13}$C. Dashed line: measured $T_2$ of PL6. Without $T_1$ the classical description overestimates the decoherence of detuned baths (Sec.~\ref{sm:notone}); panels (a) and (b) therefore give lower bounds on $T_2$.}
\end{figure*}

Figure~\ref{figS:prelim} collects calculations made with lower statistics. They were not repeated with 128 trajectories, so we use them only qualitatively. Without $T_1$ flips, $T_2$ is 0.2--0.9~ms at $10^{17}$~cm$^{-3}$ in natural material, far above the measured value. The intermediate isotope compositions give required densities comparable to those of natural and 50/50~ppm material. The isolated outliers [e.g.\ the divacancy at $10^{15}$~cm$^{-3}$ in panel (d)] come from single configurations.

\section{Tests of the kinetic Monte Carlo and of the Lindblad cluster propagation}\label{smsec:tests}
\label{sm:tests}

\begin{table}[t]
\caption{\label{tabS:tests}Tests of the implementation. All tests are part of the test suite of the code.}
\begin{ruledtabular}
\begin{tabular}{p{0.56\linewidth}p{0.38\linewidth}}
Test & Result\\
\hline
\multicolumn{2}{l}{\emph{Kinetic Monte Carlo with $T_1$ flips}}\\
$\omega=0$ (no $T_1$ flips): same event sequence as the original pair-flip-flop sampler & identical (difference 0)\\
New implementation vs.\ the one used for the production runs (same random numbers) & identical to $6\times10^{-14}$\\
$S=1/2$, no pairs: flip rate per unit & within 3\% of $\omega$ ($2\times10^4$ events)\\
$S=1/2$: $\langle x(0)x(t)\rangle/\langle x^2\rangle$ vs.\ $e^{-t/T_1}$ & within statistical error\\
$S=1$: $m_s=0$ population vs.\ $1/3+(2/3)e^{-3\omega t}$ & within 0.03\\
Ladder transitions for $S=1/2$, 1, 3/2 & $\Delta\langle S^z\rangle=\pm1$\\
Tightened thinning bound: bound $\leq$ original; accepted events (6 seeds) & $9.448(20)\times10^5$ vs.\ $9.468(17)\times10^5$\\
\multicolumn{2}{l}{\emph{Lindblad cluster propagation [\smLindEq]}}\\
No dissipation vs.\ unitary propagators (free decay, Hahn echo) & $10^{-12}$\\
Empty jump lists vs.\ original DMF-CCE2 & $10^{-10}$\\
Isolated $S=1/2$ unit with $T_1$ jumps vs.\ two-state Markov (telegraph) transfer matrix & $10^{-3}$ (non-secular terms)\\
Factorized pair dissipator vs.\ dense $(D^2\times D^2)$ dissipator, $S=3/2$ & $10^{-12}$\\
$T_1$ jumps shorten the echo; $\mathrm{pure}=\mathrm{True}$ rejected & passed\\
\end{tabular}
\end{ruledtabular}
\end{table}

Table~\ref{tabS:tests} summarizes the tests. Two of them check the physics directly. For an isolated spin-1/2 unit with $T_1$ jumps and no mean field, the Lindblad equation [\smLindEq] keeps the cluster diagonal in the $S^z$ basis. It then reduces to a two-state Markov process with rate $\omega$ in each direction, which imprints a phase on the qubit. This is the classical telegraph model, which the classical-bath description samples by trajectories. The agreement to $10^{-3}$, limited by the non-secular hyperfine terms, confirms that the two descriptions coincide for an independent unit. The comparison in the main text therefore isolates the effect of the coherent pair dynamics. The second test, the tightened thinning bound, shows that it changes only the random-number usage: the mean number of accepted events over six seeds agrees within $0.8\sigma$.

The nuclear CCE was checked on NV$^-$ in natural diamond: the $^{13}$C-limited $T_2^*$ is 1.59~$\mu$s for single configurations (median) and 1.09~$\mu$s for the ensemble average. Blinder \emph{et al.} measured 1.48~$\mu$s~\cite{Blinder2024}.

\section{Comparison without $T_1$ flips}\label{smsec:noT1}
\label{sm:notone}

\begin{table*}[t]
\caption{\label{tabS:notone}Electron-bath $T_2$ ($\mu$s) at $10^{17}$~cm$^{-3}$ (last row: $3\times10^{16}$~cm$^{-3}$) without $T_1$ flips. Values are $1/e$ times of curves averaged over three configurations, with a window of 1~ms; ``$>1000$'' means the curve stays above $1/e$ (end value in parentheses). Static: static mean field ($\lambda=0$).}
\begin{ruledtabular}
\begin{tabular}{lcccc}
Bath, isotopes & $N_\mathrm{dyn}$ & static & DMF-CCE2 & classical (128)\\
\hline
$S=1/2$, natural & 14 & $>1000$ (0.88) & $>1000$ (0.66) & 855\\
$V_\mathrm{Si}^-$, natural & 16 & $>1000$ (0.95) & $>1000$ (0.74) & 518\\
$V_\mathrm{Si}V_\mathrm{C}^0$, 50/50~ppm & 16 & $>1000$ (0.95) & $>1000$ (0.63) & 523\\
$S=1/2$, 50/50~ppm & 628 & 187 & 108 & 102\\
$V_\mathrm{Si}^-$, 50/50~ppm & 446 & $>1000$ (0.77) & 164 & 126\\
$V_\mathrm{C}^-$, 50/50~ppm & 532 & 124 & 105 & 102\\
$S=1/2$, 50/50~ppm, $3\times10^{16}$ & 414 & 596 & 356 & 377\\
\end{tabular}
\end{ruledtabular}
\end{table*}

\begin{figure*}[t]
\includegraphics[width=\linewidth]{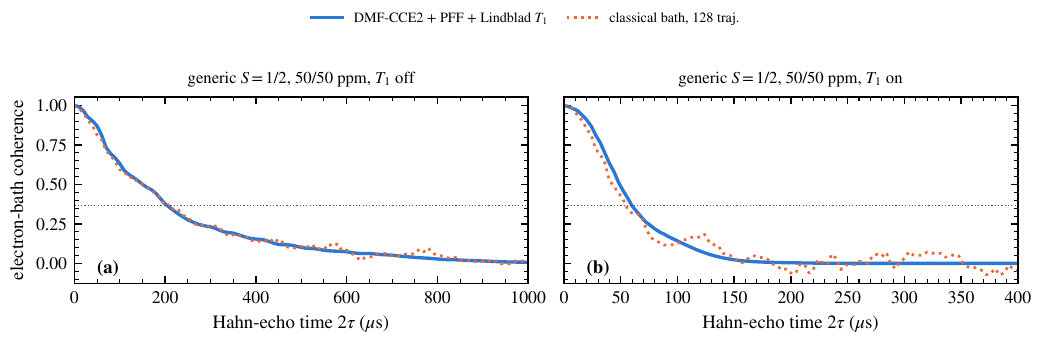}
\caption{\label{figS:s12}Generic $S=1/2$ bath at $10^{17}$~cm$^{-3}$ in 50/50~ppm material: quantum DMF-CCE2 (solid) and classical-bath description with 128 trajectories (dotted). (a)~Without $T_1$ flips; (b)~with $T_1$ flips (Lindblad jumps inside the clusters).}
\end{figure*}

Table~\ref{tabS:notone} shows that, without $T_1$ flips, the agreement depends on the bath. For resonant baths with many dynamical pairs ($S=1/2$, $V_\mathrm{C}^-$ and $V_\mathrm{Si}^-$ in 50/50~ppm material), the classical description lies within 25\% of the DMF-CCE2. In these baths flip-flops move the bath and dephase it in much the same way as an incoherent process. For detuned baths with few dynamical pairs (natural abundance, or the strain-detuned spin-1 bath), the classical description decays at least twice as fast.

Adding $T_1$ flips removes this dependence (\smValTab; Fig.~\ref{figS:s12}). The condition for the classical description is therefore that incoherent processes move the bath. A resonant flip-flop network satisfies it approximately, and spin--lattice relaxation satisfies it at room temperature.

\section{Bound from the qubit's own $T_1$}\label{smsec:qubitT1}
\label{sm:ovT1}
Spin--lattice relaxation of the qubit multiplies the coherence by $e^{-t/2T_1}$ for the $\{0,-1\}$ subspace of an $S=1$ centre. Combined with the nuclear Hahn-echo envelope of natural material, the measured $T_1$ values give $T_2\leq292~\mu$s ($T_1=149~\mu$s~\cite{Li2022}) and $348~\mu$s ($T_1=183~\mu$s~\cite{Zhao2026}). A hypothetical $T_1=15.5~\mu$s would be needed to explain $T_2=30.7~\mu$s by qubit relaxation alone. This is an order of magnitude below the measured values.

\section{Upper bound on the irradiation-induced vacancy density}\label{smsec:displacement}
\label{sm:displacement}
Electron irradiation displaces lattice atoms by relativistic Coulomb scattering on the nuclei. SRIM cannot transport electrons. We therefore follow Campbell and Mainwood~\cite{Campbell2000}: the primary recoils are generated from the electron--nucleus cross-section, and their further displacements are counted separately. We use the McKinley--Feshbach approximation to the Mott cross-section~\cite{McKinley1948}, valid for $Z/137\lesssim0.2$ ($0.10$ for Si):
\begin{align}
\frac{d\sigma}{dT}={}&\pi r_e^2Z^2\,\frac{1-\beta^2}{\beta^4}\,\frac{T_m}{T^2}\nonumber\\
&\times\Bigl[1-\beta^2\frac{T}{T_m}+\pi\alpha Z\beta\Bigl(\sqrt{T/T_m}-\frac{T}{T_m}\Bigr)\Bigr],\\
T_m={}&\frac{2E(E+2m_ec^2)}{Mc^2}.
\end{align}
Here $E$ is the electron kinetic energy, $\beta=v/c$, $r_e$ the classical electron radius, $\alpha$ the fine-structure constant and $M$ the mass of the struck nucleus. Integrating from the threshold displacement energy $T_d$ to $T_m$ gives the displacement cross-section $\sigma_d$. The introduction rate is $\eta=n\sigma_d$, with $n=4.82\times10^{22}$~cm$^{-3}$ for each sublattice. At 2~MeV, $T_m=0.46$~keV for Si and 1.1~keV for C, so the recoils are close to threshold. We count their secondary displacements with the Norgett--Robinson--Torrens expression $\nu(T)=0.8\,T/2\bar T_d$ for $T>2.5\bar T_d$ ($\nu=1$ otherwise), where $\bar T_d$ is the mean of the two thresholds and electronic losses are neglected. The thresholds are taken from the molecular-dynamics study of 4H-SiC by Li \emph{et al.}~\cite{Li2019TDE}, both the minimum and the direction-averaged values, and from the minimum values for 3C/6H-SiC quoted there.

\begin{table*}[t]
\caption{\label{tabS:displacement}Displacement rates in 4H-SiC from the McKinley--Feshbach cross-section, without recombination. $\eta_\mathrm{Si}$, $\eta_\mathrm{C}$: primary Si and C displacements at 2~MeV. Last two columns: total including secondary displacements (NRT) at 2 and 3~MeV.}
\begin{ruledtabular}
\begin{tabular}{lccccc}
$T_d$ (Si/C) & $\eta_\mathrm{Si}$ & $\eta_\mathrm{C}$ & $\eta_\mathrm{Si}+\eta_\mathrm{C}$ & NRT, 2~MeV & NRT, 3~MeV\\
(eV) & (cm$^{-1}$) & (cm$^{-1}$) & (cm$^{-1}$) & (cm$^{-1}$) & (cm$^{-1}$)\\
\hline
35/21 (min., 3C/6H)~\cite{Li2019TDE} & 1.12 & 0.93 & 2.06 & 2.78 & 3.40\\
41/16 (min., 4H)~\cite{Li2019TDE} & 0.92 & 1.25 & 2.17 & 2.87 & 3.47\\
66/24 (average, 4H)~\cite{Li2019TDE} & 0.48 & 0.81 & 1.29 & 1.56 & 1.94\\
\end{tabular}
\end{ruledtabular}
\end{table*}

Table~\ref{tabS:displacement} gives 1.3--2.9~cm$^{-1}$ at 2~MeV. Raising the energy to 3~MeV increases the rate by at most 25\%, so the difference in electron energy between Ref.~\cite{Umeda2007} and Ref.~\cite{Shiotani2026} is minor. These rates neglect the recombination of close Frenkel pairs and are upper bounds. In diamond, all measured vacancy densities lie below such recombination-free simulations~\cite{Alsid2019}. The EPR rate of 0.15~cm$^{-1}$ derived from Ref.~\cite{Umeda2007} (\smDisc) is 4--8\% of the computed rate at 3~MeV.

For the single-defect sample ($2\times10^{13}$~cm$^{-2}$) the bound gives at most $6\times10^{13}$~cm$^{-3}$ vacancies in any charge state. This is more than three orders of magnitude below the $3\times10^{17}$~cm$^{-3}$ required for $T_2$. The bound depends only on the cross-section and the threshold energies, not on the irradiation temperature, the anneal or the Fermi level. For the highest ensemble dose ($10^{17}$~cm$^{-2}$) the bound, $3\times10^{17}$~cm$^{-3}$, does not exclude a vacancy bath. There the EPR-based estimate of the main text applies.

\section{PL5 at zero field and PL6 at 10.3~mT: methods}\label{smsec:pl5}
\label{sm:pl5}
\paragraph*{Centres.} PL6 is the axial hh configuration with $D=1350.44$~MHz along $c$. PL5 is the basal kh configuration~\cite{Shiotani2026}: $V_\mathrm{Si}$ on a k site and O on one of its three basal C neighbours, at $109.5^\circ$ from $c$. Its ZFS tensor has $D=1358.77$~MHz along this bond and $E=15.81$~MHz, with $x'$ in the mirror plane that contains $c$. The qubit levels are the two lowest eigenstates of the central-spin Hamiltonian $\mathbf{S}\cdot\mathsf{D}\cdot\mathbf{S}+\gamma_e\mathbf{B}\cdot\mathbf{S}$. These are $|0\rangle,|{-1}\rangle$ for PL6 at 10.3 and 30~mT ($f=1061.7$ and 509.4~MHz), and $|Z\rangle,|X\rangle$ for PL5 at zero field ($f=D-E=1342.96$~MHz, the transition measured in Ref.~\cite{Shiotani2026}).

\paragraph*{Nuclear bath.} $^{29}$Si and $^{13}$C at natural abundance within 40~\AA\ (minimum distance 4~\AA), the vacancy and O sites removed, are treated by the generalized CCE2: the central spin, with its full Hamiltonian, is part of every cluster, and the pair cutoff is 8~\AA. This includes the second-order hyperfine coupling that remains at the clock transition. The results are averaged over 16 configurations. For PL6 at 10.3~mT, the Hahn echo is evaluated at the $^{29}$Si revivals ($2\tau=2k/f_L$); the $^{13}$C modulation that remains there is removed by taking the running maximum over six revivals. In the same scheme, PL6 at 30~mT gives $T_2^*=2.1~\mu$s (median of configurations), consistent with the conventional CCE2 of the main text.

\paragraph*{Electron bath.} Generic $S=1/2$ centres ($g=2.003$) at random positions (about 250 within the sphere) flip between $\pm1/2$ at the rate $1/2T_1$. Pair flip-flops are left out, which is accurate in natural material up to $10^{17}$~cm$^{-3}$ (\smFFsec). Each bath spin $k$ acts on the qubit through the point-dipole tensor $\mathsf{J}_k$ as a field $\mathbf{h}(t)=\sum_k x_k(t)\,\mathsf{J}_k\mathbf{n}_k$. The quantization axis $\mathbf{n}_k$ is $c$ at 10.3 and 30~mT. At zero field it is set by the spin's own hyperfine field and is taken as random; $\mathbf{n}_k=c$ gives the same conclusion. At every time step (0.5~$\mu$s) the qubit frequency is obtained by diagonalizing $\mathbf{S}\cdot\mathsf{D}\cdot\mathbf{S}+\gamma_e\mathbf{B}\cdot\mathbf{S}+\mathbf{h}(t)\cdot\mathbf{S}$, assuming adiabatic following, which holds since $|\mathbf{h}|\ll E$. The phase is accumulated with the echo filter. For PL6 this reduces to the secular coupling of the main text; it reproduces the $T_1$-driven $T_2$ of \smTtwoFig\ within 15\% up to $10^{17}$~cm$^{-3}$ and 25\% at $3\times10^{17}$~cm$^{-3}$, where flip-flops start to contribute. The same 128 trajectories per configuration are used for all centres and fields, with 16 configurations at zero field and 10.3~mT and eight for the field dependence of PL5.

\begin{table}[t]
\caption{\label{tabS:pl5}Computed and measured coherence times ($\mu$s) of PL5 at zero field and PL6 at 10.3~mT, natural abundance. Electron bath: generic $S=1/2$, $T_1=100~\mu$s, combined with the nuclear bath.}
\begin{ruledtabular}
\begin{tabular}{lcc}
 & PL5, 0~mT & PL6, 10.3~mT\\
\hline
$T_2^*$, nuclear & 750 & 1.5\\
$T_2$, nuclear & 8000 & 1300\\
$T_2$, $+10^{17}$~cm$^{-3}$ & $>1000$ & 82\\
$T_2$, $+3\times10^{17}$~cm$^{-3}$ & $>1000$ & 43\\
\hline
$T_2^*$, measured~\cite{Shiotani2026} & 5.19 & 2.90\\
$T_2$, measured~\cite{Shiotani2026} & 27.7 & 30.7\\
\end{tabular}
\end{ruledtabular}
\end{table}

\paragraph*{Other transitions and double-quantum coherences.} The same calculations were repeated for the other transitions proposed as tests (\smDisc), with the qubit levels chosen among the eigenstates as listed in Table~\ref{tabS:dq}. All transitions of PL5 at zero field are clock transitions. In the magnetic baths they keep $T_2^*$ above 0.3~ms and $T_2$ above 1~ms. The $|X\rangle\leftrightarrow|Y\rangle$ coherence is about twice as sensitive as the single-quantum ones. For PL6 the double-quantum electron-bath $T_2$ is 0.5--0.7 times the single-quantum value at every density and bath $T_1$. The nuclear bath gives the double-quantum echo of PL6 a deep electron-spin-echo envelope modulation: in the ensemble average it reduces the envelope to 0.1--0.35 at 10.3~mT and to 0.6--0.7 at 30~mT, without further decay up to 300~$\mu$s. This modulation is reproducible for a given centre but complicates the analysis, so fields of 30~mT or more are preferable.

\begin{table*}[t]
\caption{\label{tabS:dq}Magnetic-bath predictions for the transitions proposed as tests (natural abundance). Nuclear: generalized CCE2, $1/e$ times of the average over 16 configurations. Electron: generic $S=1/2$ bath, $T_1=100~\mu$s; for PL5 the echo remaining after 1~ms at $3\times10^{17}$~cm$^{-3}$, for PL6 the $1/e$ time at $10^{17}$ and $3\times10^{17}$~cm$^{-3}$.}
\begin{ruledtabular}
\begin{tabular}{lccc}
 & $T_2^*$, nuclear & $T_2$, nuclear & electron bath\\
\hline
PL5 $|Z\rangle\leftrightarrow|X\rangle$ ($D-E$) & 0.75~ms & 8.0~ms & 0.84\\
PL5 $|Z\rangle\leftrightarrow|Y\rangle$ ($D+E$) & 0.74~ms & 7.4~ms & 0.91\\
PL5 $|X\rangle\leftrightarrow|Y\rangle$ ($2E$) & 0.37~ms & 4.8~ms & 0.73\\
PL6 $|0\rangle\leftrightarrow|{-1}\rangle$, 10.3~mT & 1.5~$\mu$s & 1.3~ms & 83, 43~$\mu$s\\
PL6 $|{-1}\rangle\leftrightarrow|{+1}\rangle$, 10.3~mT & 0.8~$\mu$s & ESEEM & 48, 27~$\mu$s\\
\end{tabular}
\end{ruledtabular}
\end{table*}

\begin{figure*}[t]
\includegraphics[width=\textwidth]{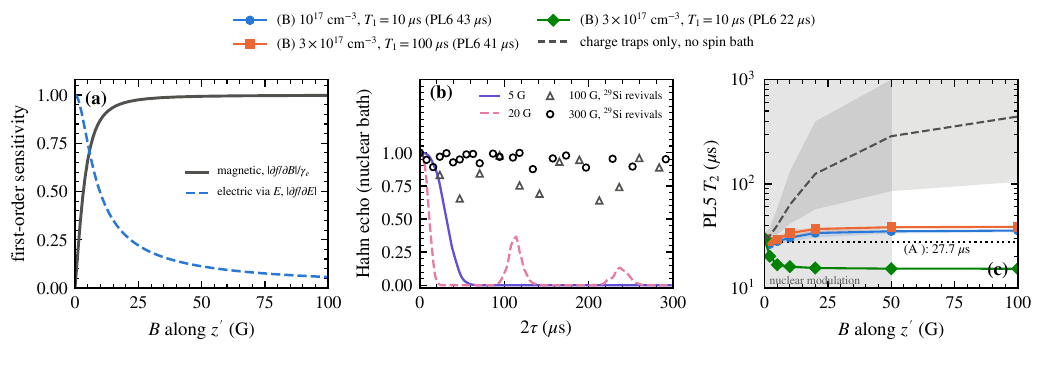}
\caption{\label{figS:pl5field}PL5 with a static field $B$ along its defect axis $z'$. (a)~First-order sensitivity of the $|Z\rangle\leftrightarrow|X\rangle$ ($D-E$) transition to the field (relative to $\gamma_e$, solid) and to a change of $E$ (dashed). (b)~Hahn echo in the natural-abundance nuclear bath (generalized CCE2): continuous curves at 5 and 20~G (8 configurations), and the envelope at the $^{29}$Si revivals at 100 and 300~G (12 configurations). (c)~Predicted PL5 $T_2$. Dotted line: reading (A$'$), noise acting on $D$. Symbols: reading (B), charge traps that reproduce the zero-field echo, with the $d_\perp$ term scaled by $E/\sqrt{E^2+(\gamma_eB)^2}$, combined with a generic $S=1/2$ bath (eight configurations, 128 trajectories); lines are medians over switching rates of $10^3$--$10^6$~s$^{-1}$ and $d_\parallel=0.96$--3~Hz\,cm/V, and bands give their range. The legend gives the bath and the magnetic $T_2$ it gives PL6 at 10.3~mT. Dashed line and grey band: the same traps without a spin bath (band edge at $10^3~\mu$s: no $1/e$ decay within 1~ms). Shaded: fields at which the nuclear modulation must be resolved.}
\end{figure*}

\paragraph*{PL5 away from the clock point.}
A static field along the PL5 defect axis $z'$, the $\mathrm{O_C}$--$V_\mathrm{Si}$ bond at $109.5^\circ$ from $c$, mixes $|X\rangle$ and $|Y\rangle$ through $S_{z'}$. The $D-E$ transition then lies at $D-\sqrt{E^2+(\gamma_eB)^2}$. Its first-order magnetic sensitivity rises from zero to $\gamma_eB/\sqrt{E^2+(\gamma_eB)^2}$ of the free-electron value, and its first-order sensitivity to a change of $E$ falls from one to $E/\sqrt{E^2+(\gamma_eB)^2}$ [Fig.~\ref{figS:pl5field}(a)]. The two cross at $\gamma_eB=E$, about 5.6~G. The magnetic sensitivity reaches 0.66 at 5~G and 0.96 at 20~G; the sensitivity to $E$ is 0.27 at 20~G and 0.02 at 300~G. A change of $D$ shifts the transition fully at every field. The field therefore exchanges protection against magnetic noise for protection against noise that acts through $E$, which includes the $d_\perp$ channel of charge noise (Sec.~\ref{smsec:charge}). Jamonneau \emph{et al.}~\cite{Jamonneau2016} analysed the same competition for NV centres, whose strain-split $|{\pm1}\rangle$ levels form a clock point at zero field: depending on whether magnetic or electric noise dominates, the zero-field $T_2^*$ of a single NV centre shows a peak or a dip as the field is swept. PL5 is the same situation with an intrinsic splitting $2E=31.6$~MHz in place of the strain splitting. A field perpendicular to $z'$ couples $|Z\rangle$ to $|X\rangle$ or $|Y\rangle$ and acts only in second order. A field along $c$ has a projection of $\cos109.5^\circ\approx-0.33$ on $z'$, so it also breaks the clock point, but at three times the field and with a more complicated level structure. We computed the Hahn echo of PL5 for fields along $z'$ with the methods above. Below about 50~G the nuclear bath alone collapses the echo within 20--60~$\mu$s and produces deep $^{29}$Si modulation [Fig.~\ref{figS:pl5field}(b)]. At 300~G the envelope at the $^{29}$Si revivals stays above 0.9 up to 0.5~ms. The field should therefore be about 300~G or more, and the echo should be read at the revivals. The electron-bath echo saturates above about 20~G. Figure~\ref{figS:pl5field}(c) shows the predicted PL5 $T_2$ for the two readings of the main text. In (A$'$) the noise acts on $D$ through axial strain, and $T_2$ stays at 27.7~$\mu$s. In (B) the zero-field echo of PL5 is set by charge traps acting mainly through $d_\perp$, that is, through $E$. We take the trap densities of Table~\ref{tabS:charge} that reproduce it, for switching rates of $10^3$--$10^6$~s$^{-1}$ and $d_\parallel=0.96$--3~Hz\,cm/V, and scale the $d_\perp$ term by $E/\sqrt{E^2+(\gamma_eB)^2}$. At 300~G the electric sensitivity of PL5 then drops by a factor of 10--30, to the $d_\parallel$ level, and the magnetic bath takes over. For baths that give PL6 a magnetic $T_2$ of 22--43~$\mu$s, close to the measured 30.7~$\mu$s, PL5 reaches 15--39~$\mu$s above 50~G, 0.7--0.95 times the PL6 value. Without a spin bath the same traps would let $T_2$ rise above 0.1~ms. A large increase of $T_2$ at high field would therefore show that the zero-field noise of PL5 acts through $E$ and that no dense spin bath is present. The high-field $T_2$ does not by itself separate (A$'$) from (B), because the magnetic bath of (B) gives PL6 a $T_2$ close to that of PL5. The two readings differ in the response to electric perturbations: in (B) illumination, the Fermi level and applied electric fields change the zero-field PL5 echo, and this dependence nearly disappears at 300~G; in (A$'$) it is absent at both fields.

\section{Electric noise from charge traps}\label{smsec:charge}
We estimated the effect of fluctuating charges on PL6 and PL5 with the measured ground-state spin Stark coefficients of Ref.~\cite{Falk2014} (Table~I there): $d_\parallel=0.96$~Hz\,cm/V for PL6, and $d_\perp=32.5$~Hz\,cm/V and $d_\parallel<3$~Hz\,cm/V for PL5. Point-charge traps are placed at random with density $n_t$, outside a minimum distance of 2~nm. Each trap switches between charge 0 and $e$ as a symmetric random telegraph with rate $\gamma$ in each direction. Its Coulomb field at the qubit is $\mathbf{F}=e\hat{\mathbf{r}}/(4\pi\varepsilon_0\varepsilon_rr^2)$ with $\varepsilon_r=10$. The PL6 transition $|0\rangle\leftrightarrow|{-1}\rangle$ at 10.3~mT shifts by $d_\parallel F_z$. The transverse terms couple $|{\pm1}\rangle$ and enter in second order, suppressed by $2\gamma_eB\approx0.58$~GHz. The PL5 transition $|Z\rangle\leftrightarrow|X\rangle$ at zero field shifts by $d_\parallel F_{z'}+d_\perp F_{x'}$, with $z'$ along the defect axis and $x'$ perpendicular to it; because the traps are distributed isotropically, only the orthogonality of the two axes matters. Because the traps switch independently, the Hahn-echo coherence is the product of single-trap factors. Each factor is computed exactly from the $2\times2$ transfer matrix of the telegraph process. We report the median $1/e$ time over 12 trap configurations and include up to 4000 traps per configuration. Neglecting traps beyond this radius overestimates the required densities by about 20\%.

Table~\ref{tabS:charge} lists the results. For any $\gamma$ between $10^3$ and $10^6$~s$^{-1}$, the PL6 echo requires $0.8$--$10\times10^{18}$~cm$^{-3}$ of traps. At these densities PL5 decays in 0.5--4.6~$\mu$s, 6--60 times faster than measured. The result does not change when $d_\parallel$ of PL5 is raised from 0.96 to its upper bound of 3~Hz\,cm/V. Conversely, the trap density that reproduces the PL5 echo leaves PL6 with $T_2\geq0.23$~ms. Charge noise of a single kind therefore cannot give both centres their measured $T_2$.

\begin{table*}[t]
\caption{\label{tabS:charge}Charge-trap densities $n_t$ that reproduce the measured Hahn-echo times of PL6 (30.7~$\mu$s) and PL5 (27.7~$\mu$s), and the $T_2$ of the other centre at that density, for switching rate $\gamma$.}
\begin{ruledtabular}
\begin{tabular}{ccccc}
$\gamma$ (s$^{-1}$) & $n_t$ for PL6 (cm$^{-3}$) & PL5 $T_2$ & $n_t$ for PL5 (cm$^{-3}$) & PL6 $T_2$\\
\hline
$10^3$ & $1.0\times10^{19}$ & 4.6~$\mu$s & $9.5\times10^{16}$ & 0.23~ms\\
$10^4$ & $1.5\times10^{18}$ & 3.6~$\mu$s & $9.8\times10^{15}$ & 0.38~ms\\
$10^5$ & $7.8\times10^{17}$ & 2.1~$\mu$s & $3.7\times10^{15}$ & $>5$~ms\\
$10^6$ & $3.2\times10^{18}$ & 0.5~$\mu$s & $1.5\times10^{16}$ & $>5$~ms\\
\end{tabular}
\end{ruledtabular}
\end{table*}

\section{Code and data availability}\label{smsec:code}
The calculations used the in-house code \texttt{dynacce}. The kinetic Monte Carlo with $T_1$ flips and the Lindblad dynamical-mean-field propagation are part of it, and both are off by default. The analysis scripts and the data underlying all figures are available from the corresponding author upon reasonable request.

\end{document}